\def\PMACDarkMode{0} 
\def\PMACDarkText{lime}   \def\PMACDarkPage{black}
\def\PMACLightText{black} \def\PMACLightPage{white}

\RequirePackage[T1]{fontenc}
\makeatletter
\IfFileExists{IEEEtran.cls}{%
  \documentclass[onecolumn,11pt,draft]{IEEEtran}%
}{%
  \documentclass[letterpaper,11pt,onecolumn]{article}%
  \usepackage[margin=1in,headheight=14pt,headsep=0.28in,footskip=0.45in]{geometry}
  \usepackage{times,fancyhdr,titlesec}
  
  \renewcommand{\thesection}{\Roman{section}}
  \renewcommand{\thesubsection}{\Alph{subsection}}
  \renewcommand{\thesubsubsection}{\arabic{subsubsection}}
  \makeatletter
  \renewcommand{\p@subsection}{\thesection-}
  \renewcommand{\p@subsubsection}{\thesection-\thesubsection}
  \renewcommand{\l@section}{\@dottedtocline{1}{0em}{2.4em}}
  \renewcommand{\l@subsection}{\@dottedtocline{2}{2.4em}{2em}}
  \makeatother
  \newcommand{\appendices}{\appendix
    \titleformat{\section}[display]{\centering\normalfont\scshape\large}
      {Appendix \thesection}{1pt}{}}
  \titleformat{\section}{\centering\normalfont\scshape\large}{\thesection.}{0.55em}{}
  \titleformat{\subsection}{\normalfont\itshape}{\thesubsection.}{0.55em}{}
  \titleformat{\subsubsection}[runin]{\normalfont\itshape}{\thesubsubsection)}{0.55em}{}[.]
  \titleformat{\paragraph}[runin]{\normalfont\itshape}{}{0pt}{}[.]
  \titlespacing*{\section}{0pt}{11pt}{6pt}
  \titlespacing*{\subsection}{0pt}{9pt}{5pt}
  \titlespacing*{\subsubsection}{1em}{6pt}{0.5em}
  \titlespacing*{\paragraph}{1em}{5pt}{0.5em}
  
  \newenvironment{IEEEkeywords}{\par\small\noindent\textit{Index Terms}---}{\par}
  \date{}
  \pagestyle{fancy}\fancyhf{}
  \fancyhead[R]{\footnotesize\thepage}
  \fancyfoot[L]{\footnotesize\today}\fancyfoot[R]{\footnotesize DRAFT}
  
  \raggedbottom
}

\makeatother
\DeclareTextFontCommand{\textsf}{\normalfont\sffamily}
\usepackage{tikz}
\usetikzlibrary{arrows.meta}
\usepackage{float}
\usepackage{amsmath,amssymb,amsthm,mathtools,bm}
\IfFileExists{dsfont.sty}{\usepackage{dsfont}}{}
  \providecommand{\mathds}[1]{\mathord{\mathrm{#1}\mkern-7.5mu\mathrm{#1}}}
\usepackage{booktabs,array,tabularx}
\usepackage{enumitem,microtype,cite,xcolor}
\IfFileExists{IEEEtran.cls}{\newcommand{\PMACbib}{\bibliographystyle{IEEEtran}}}{%
  \IfFileExists{mciteplus.sty}{\usepackage{mciteplus}\newcommand{\PMACbib}{\bibliographystyle{IEEEtranM}}}{%
    \newcommand{\PMACbib}{\bibliographystyle{ieeetr}}}}
\usepackage[hidelinks,final]{hyperref}
\newcommand{\proofref}[2]{\hyperlink{proof.#2}{\ref*{#1}}}
\newtheorem{theorem}{Theorem}
\newtheorem{lemma}{Lemma}
\newtheorem{proposition}{Proposition}

\newtheorem{definition}{Definition}
\newtheorem{remark}{Remark}

\newcommand{\R}{\mathbb R}
\newcommand{\Z}{\mathbb Z}
\newcommand{\N}{\mathbb N}
\newcommand{\calX}{\mathcal X}
\newcommand{\calY}{\mathcal Y}
\newcommand{\calM}{\mathcal M}
\newcommand{\NX}{\textsf{N}_{\mathcal X}}
\newcommand{\NY}{\textsf{N}_{\mathcal Y}}
\newcommand{\rank}{\operatorname{rank}}
\newcommand{\spanop}{\operatorname{span}}
\newcommand{\col}{\operatorname{col}}
\newcommand{\supp}{\operatorname{supp}}
\newcommand{\Cov}{\operatorname{Cov}}
\newcommand{\Var}{\operatorname{Var}}

\newcommand{\tr}{\operatorname{tr}}
\newcommand{\bq}{\bm q}
\newcommand{\bP}{\bm P}
\newcommand{\one}{\bm 1}
\newcommand{\zero}{\bm 0}
\newcommand{\Id}{\bm I}

\newcommand{\pe}{\textsf{P}_e^{(n)}}
\newcommand{\cmark}[1]{\overset{\mathrm{(#1)}}{=}}
\newcommand{\lmark}[1]{\overset{\mathrm{(#1)}}{\le}}
\setlist[enumerate]{leftmargin=*,itemsep=2pt,topsep=3pt}
\setlist[itemize]{leftmargin=*,itemsep=2pt,topsep=3pt}

\newcommand{\bc}{\bm c}
\hypersetup{pdftitle={Capacity Region of 2-User Discrete Memoryless Permutation Multiple-Access Channels},pdfsubject={Maximal and average error, independent encoders, and mixed-radix coding},pdfauthor={Pin-Hsun Lin, Marcel A. Mross, Jyun-Sian Wu, and Eduard A. Jorswieck}}
\title{Capacity Region of 2-User Discrete Memoryless Permutation Multiple-Access Channels}
\author{Pin-Hsun~Lin, Marcel~Andr\'e~Mross, Jyun-Sian~Wu, and Eduard~Axel~Jorswieck%
\thanks{Institute for Communications Technology,
Technische Universit\"at Braunschweig, 38106 Braunschweig, Germany.}}
\begin{document}
\ifdefined\PMACprint\def\PMACDarkMode{0}\fi
\ifnum\PMACDarkMode=1\relax
  \colorlet{pageink}{\PMACDarkText}\colorlet{pagepaper}{\PMACDarkPage}
\else
  \colorlet{pageink}{\PMACLightText}\colorlet{pagepaper}{\PMACLightPage}
\fi
\pagecolor{pagepaper}\color{pageink}
\makeatletter
\let\default@color\current@color
\makeatother

\maketitle

\begin{abstract}
We characterize the capacity region of a strictly positive
two-sender discrete memoryless permutation multiple-access channel
with independent encoders, even when the channel matrix is rank deficient.
Our main idea, inspired by vector interference alignment, is to
design the independent encoders in the vector space of changes
in the channel output distribution.
We align the two senders' contributions along shared output
directions while preserving their private directions.
Mixed-radix coding distinguishes their contributions along
each shared direction.
Let $r$ denote the rank of the channel matrix and let $d_i$ denote
the dimension of the linear span of differences between conditional
output probability vectors for input pairs that differ only in
sender~$i$'s symbol.
If $d_1,d_2>0$, the maximal- and average-error capacity regions
coincide. With rates normalized by the logarithm of the blocklength,
the region consists of all nonnegative rate pairs satisfying
$\textsf{R}_i\le d_i/2$ for $i=1,2$ and
$\textsf{R}_1+\textsf{R}_2\le(r-1)/2$.
\end{abstract}


\clearpage
\tableofcontents
\clearpage

\clearpage
\section{Introduction}
\label{sec:intro}

We consider a two-sender permutation multiple-access channel (PMAC)
with independent encoders. The two senders transmit independent
messages to a common receiver through a strictly positive discrete
memoryless multiple-access channel whose transition matrix may be
rank deficient. A uniform random permutation reorders the channel
outputs before they reach the receiver. The permutation preserves
the number of occurrences of each output symbol but hides their
original order. Our goal is to characterize the capacity region
under both maximal and average error, with rates normalized by
the logarithm of the blocklength.

For point-to-point permutation channels, Makur~\cite[Thm.~1]{Makur2020}
established the capacity lower bound $(r-1)/2$, where $r$ denotes
the rank of the channel matrix. Tang and
Polyanskiy~\cite[Thm.~1]{TangPolyanskiy2023} proved the matching
converse for strictly positive channels. Allowing the two senders
to cooperate gives the same sum-rate upper bound for the PMAC.
Lu and Makur~\cite[Thm.~5]{LuMakurPAMAC2024} characterize the
average-error capacity region of a permutation adder multiple-access
channel, where the integer sum of the input symbols passes through
a strictly positive discrete memoryless channel with an invertible
transition matrix before permutation.
For this channel, the sum-rate constraint alone determines the
capacity region. Their achievability scheme combines time sharing
with mixed-radix coding~\cite[Sec.~IV]{LuMakurPAMAC2024}.
They also characterize the capacity regions of the left-permutation
adder and permutation group-adder multiple-access
channels~\cite{LuMakurISIT2024}.

For general PMACs, independent encoding can impose additional
individual rate constraints. Our main idea is to exploit the vector space of channel output
probability mass functions (PMFs) for independent encoding.
Inspired by vector interference alignment~\cite{CadambeJafar2007},
we design the input symbol frequencies to align the two senders'
contributions along shared output directions while preserving
their private directions.
Let $d_i$ denote the dimension of the linear span of differences
between conditional output PMFs for input pairs that differ
only in sender~$i$'s symbol.
We show that, if $d_1,d_2>0$, the maximal- and average-error
capacity regions coincide and consist of all nonnegative rate pairs
satisfying $\textsf{R}_i\le d_i/2$ for $i=1,2$ and
$\textsf{R}_1+\textsf{R}_2\le(r-1)/2$.
For achievability, we extend a basis of the shared output subspace
to a basis for each sender's space. We realize each direction by
redistributing symbol counts within the intervals of a schedule
adapted from Lu and Makur~\cite[Sec.~IV]{LuMakurPAMAC2024}.
Each sender uses only its own message, with mixed-radix coding
on shared directions. We prove that the output means remain
sufficiently separated after rounding for the maximal error
probability to vanish.
For the converse, revealing the other sender's input word fixes
its symbol frequencies but can leave a different channel at each
position. Thus, the point-to-point capacity theorem does not apply
directly. The fixed marginal limits the rank of the covariance
matrix of the conditional mean of the output counts, yielding
the matching individual rate bounds under average error.

\paragraph*{Notation}
We use $\R$, $\Z$, $\N$, and $\Z_{\ge0}$ for the real numbers,
integers, positive integers, and nonnegative integers, respectively.
Vectors are columns, and a scalar has dimension one.
For integers $u\le v$, let $[u:v]:=\{u,u+1,\ldots,v\}$. An index set $[1:0]$ is empty.
For integers $u,v\in\N$ and a real matrix $\bm G\in\R^{u\times v}$, let
$\ker\bm G:=\{\bm x\in\R^v:\bm G\bm x=\zero\}$,
$\col\bm G:=\{\bm G\bm x:\bm x\in\R^v\}$, and
$\rank\bm G:=\dim(\col\bm G)$, where $\dim$ denotes the dimension of a subspace.
For a set of vectors $\mathcal A$, let $\spanop\mathcal A$ denote
its real linear span. For a subspace $\mathcal U\subseteq\R^v$, let
$\bm G\mathcal U:=\{\bm G\bm u:\bm u\in\mathcal U\}$.
For two subspaces $\mathcal U,\mathcal W\subseteq\R^v$, let $\mathcal U+\mathcal W:=
\{\bm u+\bm w:\bm u\in\mathcal U,\bm w\in\mathcal W\}$.
We write $\mathcal U^\perp$ for the orthogonal complement of
$\mathcal U$ and $\cap$ for intersection. A direct sum, denoted by
$\oplus$, gives each vector a unique decomposition into one vector
from each summand. For $k\in\N$, the symbols
$\one_k\in\R^k$, $\Id_k\in\R^{k\times k}$, and
$\bm e_j\in\R^k$ ($j\in[1:k]$) denote the all-one vector,
identity matrix, and $j$-th standard basis vector, respectively.
The symbol $\zero$ denotes a zero vector or matrix of the dimensions
required by its expression. The symbol $\otimes$ denotes the
Kronecker product, and a superscript $\top$ denotes transpose.
For an event $E$, the indicator $\mathds{1}\{E\}\in\{0,1\}$ equals one
when $E$ holds and zero otherwise. For $x\in\R$, $\lfloor x\rfloor$ and $\lceil x\rceil$ denote the
floor and ceiling. Vector inequalities are componentwise.
For $\bm x\in\R^v$, let $\|\bm x\|_\infty:=\max_j|x_j|$,
$\|\bm x\|_1:=\sum_j|x_j|$, and $\|\bm x\|_2:=(\sum_jx_j^2)^{1/2}$.
The spaces $\R^0$ and $\Z^0$ each contain only the empty vector, whose norms are zero.
We use $\sum_{j\in\emptyset}x_j=0$ and $\prod_{j\in\emptyset}x_j=1$.
For a finite alphabet $\mathcal A$, let $\mathcal P(\mathcal A)$ denote
the set of probability mass functions (PMFs) on $\mathcal A$.
We represent each PMF as a column vector in a fixed alphabet order.
For real symmetric matrices $\bm D,\bm E\in\R^{k\times k}$, we write
$\bm D\preceq\bm E$ if $\bm E-\bm D$ is positive semidefinite and
$\bm D\prec\bm E$ if it is positive definite.
We use $\Var$, $\Cov$, $\tr$, and $\det$ for variance, covariance,
trace, and determinant, respectively. Let $\supp X$ denote the support of $X$.
All entropies are in bits. We use $\log_2$ for the base-two logarithm
and let $e:=\exp(1)$.
The symbols $I(\cdot;\cdot\mid\cdot)$, $H$, and $h$ denote conditional
mutual information, discrete entropy, and differential entropy, respectively.
For PMFs $\bm p$ and $\bm q$ on the same alphabet, $D(\bm p\Vert\bm q)$
denotes relative entropy in bits.
We use italic uppercase letters for random variables and sans-serif uppercase
letters for deterministic scalars. For sender~$i$, $M_i$ denotes the random
message, $\textsf{M}_i$ the number of possible messages, and $\textsf{R}_i$ the rate.
We let $\textsf{N}_{\mathcal A}:=|\mathcal A|$.
Bold uppercase letters denote random vectors or designated matrices,
and bold lowercase letters denote deterministic vectors or vector
realizations.
Calligraphic letters denote sets. We write $\bm P_{\bm y^n}$ for the
type of $\bm y^n$, $P_{\bm X_i^n\mid M_i}$ for the conditional distribution
of the input word given the message, and $\bP$ for the channel matrix.

\section{System Model and Preliminaries}
\label{sec:model-full}
\subsection{Channel model}
Two senders communicate independent messages to one receiver through a
finite-alphabet memoryless multiple-access channel (MAC). A permutation hides
the order of channel output symbols. The channel transition probabilities are known
to the senders and receiver.
For $i\in\{1,2\}$, let $\bar{i}:=3-i$ denote the index of the other sender.
Sender~$i$ uses a finite alphabet $\calX_i$ of size
$\textsf{N}_{\mathcal X_i}:=|\calX_i|\ge2$.
Let $\NY:=|\calY|\ge2$ be the size of the output alphabet $\calY=\{1,\ldots,\NY\}$.
Let $W:\calY\times\calX_1\times\calX_2\to[0,1]$ be a fixed discrete memoryless channel (DMC).
For each input pair $(x_1,x_2)\in\calX_1\times\calX_2$,
$W(y\mid x_1,x_2)$ is the probability of output $y\in\calY$, and
$\sum_{y\in\calY}W(y\mid x_1,x_2)=1$.
The set of all PMFs on the output alphabet is
$\mathcal P(\calY):=\{\bm p\in\R_{\ge0}^{\NY}:\sum_{y\in\calY}p(y)=1\}$,
where $p(y)$ is the entry of $\bm p$ indexed by $y$.
For input pair $(x_1,x_2)$, define the output PMF
\begin{equation}
 \bq_{x_1,x_2}:=(W(1\mid x_1,x_2),\ldots,W(\NY\mid x_1,x_2))^\top\in\mathcal P(\calY).
 \label{eq:channel-output-pmf}
\end{equation}
The joint input alphabet $\calX:=\calX_1\times\calX_2$ has size
$\NX:=|\calX|=\textsf{N}_{\mathcal X_1}\textsf{N}_{\mathcal X_2}$.
Collect the channel-output PMFs as the columns of
\begin{equation}
 \bP:=[\bq_{x_1,x_2}]_{(x_1,x_2)\in\calX}\in\R^{\NY\times\NX}.
 \label{eq:channel-matrix}
\end{equation}

For the uniform count entropy bound in the converse, we assume
\begin{equation}
 \nu:=\min_{\substack{(x_1,x_2)\in\calX\\y\in\calY}}W(y\mid x_1,x_2)>0.
 \label{eq:positive}
\end{equation}

For blocklength $n\in\N$, let $M_i$ denote sender~$i$'s message,
$\calM_i^{(n)}$ its message set, $m_i\in\calM_i^{(n)}$ a realization,
and $\textsf{M}_i:=|\calM_i^{(n)}|\ge2$.
The messages are independent and uniform, so
$\Pr\{M_1=m_1,M_2=m_2\}=1/(\textsf{M}_1\textsf{M}_2)$.
Let $\bm X_i^n:=(X_{i,t})_{t=1}^n$ be sender~$i$'s input word and
$\bm x_i^n\in\calX_i^n$ a realization.
Given $M_i=m_i$, the input word has PMF $P_{\bm X_i^n\mid M_i}(\cdot\mid m_i)$.
Independent encoders satisfy
\begin{equation}
 \Pr\{\bm X_1^n=\bm x_1^n,\bm X_2^n=\bm x_2^n\mid M_1=m_1,M_2=m_2\}
 =\prod_{i=1}^2P_{\bm X_i^n\mid M_i}(\bm x_i^n\mid m_i).
 \label{eq:independent-encoder-laws}
\end{equation}
There is no feedback or message sharing. The code description and
schedule are public. Our constructed encoders will be deterministic.
Conditional on the input codewords, the pre-permutation output
$\widetilde{\bm Y}^n:=(\widetilde Y_t)_{t=1}^n\in\calY^n$,
with values $\widetilde{\bm y}^n=(\widetilde y_1,\ldots,\widetilde y_n)$,
satisfies
\begin{equation}
 \Pr\{\widetilde{\bm Y}^n=\widetilde{\bm y}^n\mid \bm X_1^n=\bm x_1^n,\bm X_2^n=\bm x_2^n\}
 =\prod_{t=1}^nW(\widetilde y_t\mid x_{1,t},x_{2,t}).
 \label{eq:dmc-product}
\end{equation}
The receiver observes $\bm Y^n:=(Y_t)_{t=1}^n=\Pi(\widetilde{\bm Y}^n)$, where $\Pi$
is uniform over all $n!$ permutations of $[1:n]$ and independent of the
messages, inputs, and channel output before permutation.
Neither the senders nor the receiver know the realization of $\Pi$.
A decoder returns $\widehat{\bm M}=(\widehat M_1,\widehat M_2)
\in\calM_1^{(n)}\times\calM_2^{(n)}$ from $\bm Y^n$.

The two-sender adder model in~\cite[Sec.~I-C]{LuMakurPAMAC2024}
is a special case in which a DMC with a strictly positive, invertible
transition matrix acts on the integer sum $x_1+x_2$.
The two-sender permutation group-adder MAC in~\cite{LuMakurISIT2024}
uses modular addition. For an integer $p\ge2$, let
$\calX_1=\calX_2=\Z_p:=\{0,\ldots,p-1\}$ and let $Q(y\mid s)$ denote the output
probability given the modular sum $s\in\Z_p$. Then
\[
 W(y\mid x_1,x_2)=Q\bigl(y\mid (x_1+x_2)\bmod p\bigr).
\]
If $Q$ is strictly positive, then this channel satisfies~\eqref{eq:positive}.
In both adder models, $\Pi$ permutes the output word.

In the left-permutation adder MAC~\cite{LuMakurISIT2024},
independent permutations $\Pi_1$ and $\Pi_2$ shuffle the two
input words before addition. At time $t$, the adder combines
$X_{1,\Pi_1(t)}$ and $X_{2,\Pi_2(t)}$.
In our PMAC, the channel always pairs $X_{1,t}$ with $X_{2,t}$
in~\eqref{eq:dmc-product}, and $\Pi$ only reorders the resulting outputs.

\subsection{Output counts and the mean output type}
\label{sec:observed-type}
We describe the receiver's observation in terms of symbol counts.
For a received word $\bm y^n=(y_1,\ldots,y_n)\in\calY^n$ and any output symbol
$y\in\calY$, define the count and empirical probability of $y$, respectively, by
\begin{equation}
 \textsf{N}(y\mid\bm y^n):=\sum_{t=1}^n\mathds{1}\{y_t=y\},\qquad
 \textsf{P}_{\bm y^n}(y):=\frac{\textsf{N}(y\mid\bm y^n)}{n}.
 \label{eq:type-count-definition}
\end{equation}
For the random received word $\bm Y^n$, let $N(y\mid\bm Y^n)$ denote the number of occurrences of $y$.
For any input word $\bm x_i^n\in\calX_i^n$,
define its empirical PMF by
$ \bm P_{\bm x_i^n}
 :=\left(\frac1n\sum_{t=1}^n
 \mathds{1}\{x_{i,t}=x_i\}\right)_{x_i\in\calX_i}.$
We collect the empirical output probabilities in the column vector
$\bm P_{\bm y^n}:=(\textsf{P}_{\bm y^n}(y))_{y=1}^{\NY}$.
For the random word $\bm Y^n$, this vector is the output type $\bm P_{\bm Y^n}$.
At blocklength $n$, define the set of output types $\mathcal P_n(\calY)$
and the type class $\mathcal T^n(P)$ of $P\in\mathcal P_n(\calY)$ by
\[
 \mathcal P_n(\calY):=\{P\in\mathcal P(\calY):nP(y)\in\Z_{\ge0}
       \text{ for every }y\in\calY\},\qquad
 \mathcal T^n(P):=\{\bm y^n\in\calY^n:\bm P_{\bm y^n}=P\}.
\]
The output type and its entries satisfy
\begin{equation}
 \begin{aligned}
 \bm P_{\bm Y^n}
 &\cmark{a}\bm P_{\widetilde{\bm Y}^n}
 \cmark{b}\frac1n\bigl(N(1\mid\bm Y^n),\ldots,N(\NY\mid\bm Y^n)\bigr)^\top
 \in\mathcal P_n(\calY),\\
 {[\bm P_{\bm Y^n}]_y}
 &\cmark{c}\frac{N(y\mid\bm Y^n)}{n}
 \cmark{d}\frac1n\sum_{t=1}^n\mathds{1}\{Y_t=y\},\qquad y\in\calY,
 \end{aligned}
 \label{eq:empirical-vector}
\end{equation}
where (a) holds because permutation preserves counts, (b) writes the
type as a vector of empirical probabilities, (c) selects its $y$th
entry, and (d) expands the count using~\eqref{eq:type-count-definition}.

Let $\bm M:=(M_1,M_2)$ and fix a message pair $\bm m=(m_1,m_2)$.
For deterministic encoders, $\bm M=\bm m$ fixes both input words
$\bm x_i^n(m_i)$, $i=1,2$.
The joint input type records the fraction of channel uses assigned to
each input pair. For $(x_1,x_2)\in\calX$, this fraction is
\[
 \rho_{\bm m}(x_1,x_2):=\frac1n\sum_{t=1}^n
 \mathds{1}\{x_{1,t}(m_1)=x_1,x_{2,t}(m_2)=x_2\}.
\]
Write $x_{i,t}$ for $x_{i,t}(m_i)$. For $y\in\calY$, the $y$th
entry $c_{n,y}(\bm m)$ of the mean output type satisfies
\[
 \thickmuskip=3mu
\begin{aligned}
 c_{n,y}(\bm m)
 &:=\mathbb E_{\bm Y^n\mid\bm M=\bm m}\bigl[[\bm P_{\bm Y^n}]_y\bigr]
 \cmark{a}\frac1n\sum_{t=1}^n\Pr\{\widetilde Y_t=y\mid\bm M=\bm m\}\\
 &\cmark{b}\frac1n\sum_{t=1}^n W(y\mid x_{1,t},x_{2,t})\\
 &\cmark{c}\frac1n\sum_{t=1}^n\sum_{(x_1,x_2)\in\calX}
     \mathds{1}\{x_{1,t}=x_1,x_{2,t}=x_2\}\,W(y\mid x_1,x_2)\\
 &\cmark{d}\sum_{(x_1,x_2)\in\calX}
     \underbrace{\frac1n\sum_{t=1}^n
       \mathds{1}\{x_{1,t}=x_1,x_{2,t}=x_2\}}_{\displaystyle\rho_{\bm m}(x_1,x_2)}
     W(y\mid x_1,x_2)\\
 &={\displaystyle\sum_{(x_1,x_2)\in\calX}
     \rho_{\bm m}(x_1,x_2)\,W(y\mid x_1,x_2)},
 \end{aligned}
\]
where (a) uses count preservation in~\eqref{eq:empirical-vector} and
linearity of expectation, (b) uses~\eqref{eq:dmc-product} for the fixed input words,
(c) holds because only $(x_1,x_2)=(x_{1,t},x_{2,t})$ gives a nonzero indicator at time $t$,
and (d) interchanges the finite sums and factors out $W(y\mid x_1,x_2)$, which does not depend on $t$.

Form the column vector $\bm\rho_{\bm m}$ by stacking the entries
$\rho_{\bm m}(x_1,x_2)$ in the same order as the columns of $\bP$
in~\eqref{eq:channel-matrix}.
The mean output type for message pair $\bm m$ is
\begin{equation}
 \bc_n(\bm m):=\mathbb E_{\bm Y^n\mid\bm M=\bm m}[\bm P_{\bm Y^n}]
 \cmark{a}\sum_{(x_1,x_2)\in\calX}\rho_{\bm m}(x_1,x_2)\,\bq_{x_1,x_2}
 \cmark{b}\bP\bm\rho_{\bm m},
 \label{eq:actual-mean}
\end{equation}
where (a) collects the preceding scalar expressions using~\eqref{eq:channel-output-pmf},
and (b) uses~\eqref{eq:channel-matrix}.
Thus $\bc_n(\bm m)$ is a convex combination of the columns of $\bP$.

We extend the output-type sufficiency argument
in~\cite[Eq.~(47)]{Makur2020} to a receiver with side information $B$.
Let $A$ denote the random variable of interest.
\begin{lemma}
\label{lem:type-sufficiency}
If $\Pi$ is uniformly distributed over all $n!$ permutations
and independent of $(A,B,\widetilde{\bm Y}^n)$, then
\begin{equation}
 I(A;\bm Y^n\mid B)=I(A;\bm P_{\bm Y^n}\mid B).
 \label{eq:sufficiency}
\end{equation}
\end{lemma}
\noindent The proof is relegated to Appendix~\proofref{app:proof-observation}{type-sufficiency}.
For message decoding, take $A=\bm M$ and $B$ constant.
To bound sender~$i$'s rate, take $A=\bm X_i^n$ and $B=\bm X_{\bar{i}}^n$.

\subsection{Codes, error probabilities, and rates}
\label{sec:coding-scheme}
\subsubsection{Code and reliability criteria}
Fix $n\ge2$ and integers $\textsf{M}_1,\textsf{M}_2\ge2$, and suppress the fixed
blocklength in the names of the encoding and decoding functions.
\begin{definition}[PMAC code]\label{def:pmac-code}
An $(\textsf{M}_1,\textsf{M}_2,n)$ deterministic PMAC code has message sets
$\calM_i^{(n)}:=[1:\textsf{M}_i]$. Its two local encoders and its decoder
are maps of the form
\begin{equation}
 f_i:\calM_i^{(n)}\longrightarrow\calX_i^n\quad(i=1,2),\qquad
 g:\calY^n\longrightarrow\calM_1^{(n)}\times\calM_2^{(n)}.
 \label{eq:pmac-code-functions}
\end{equation}
The receiver returns $\widehat{\bm M}=g(\bm Y^n)$.
\end{definition}

\begin{figure}[H]
\centering
\resizebox{\linewidth}{!}{%
\begin{tikzpicture}[
  x=1cm,y=1cm,
  every node/.style={text=pageink},
  block/.style={draw=pageink,rounded corners=1.5pt,thick,align=center,
                minimum height=1.05cm,inner sep=5pt,font=\small},
  flow/.style={draw=pageink,-{Latex[length=2.2mm,width=1.5mm]},thick},
  signal/.style={font=\small,fill=pagepaper,inner sep=2pt}
]
\node (msg1) at (-0.45,0.85) {$M_1$};
\node (msg2) at (-0.45,-0.85) {$M_2$};
\node[block,minimum width=1.5cm] (enc1) at (1.3,0.85)
  {Encoder 1\\$f_1$};
\node[block,minimum width=1.5cm] (enc2) at (1.3,-0.85)
  {Encoder 2\\$f_2$};
\node[block,minimum width=2.15cm,minimum height=2.6cm] (channel) at (5.05,0)
  {DMC\\$W(y\mid x_1,x_2)$};
\node[block,minimum width=1.8cm] (perm) at (8.55,0)
  {Permutation\\$\Pi$};
\node[block,minimum width=1.55cm] (dec) at (11.95,0)
  {Decoder\\$g$};
\node[align=left,font=\small,anchor=west] (estimate) at (14.0,0)
  {$\widehat{\bm M}$\\$=(\widehat M_1,\widehat M_2)$};
\draw[flow] (msg1.east) -- (enc1.west);
\draw[flow] (msg2.east) -- (enc2.west);
\draw[flow] (enc1.east) -- node[signal,above] {$\bm X_1^n$}
  ([yshift=0.85cm]channel.west);
\draw[flow] (enc2.east) -- node[signal,below] {$\bm X_2^n$}
  ([yshift=-0.85cm]channel.west);
\draw[flow] (channel.east) -- node[signal,above] {$\widetilde{\bm Y}^n$} (perm.west);
\draw[flow] (perm.east) -- node[signal,above] {$\bm Y^n$} (dec.west);
\draw[flow] (dec.east) -- (estimate.west);
\end{tikzpicture}%
}
\caption{The two-sender PMAC. The decoder uses the received type $\bm P_{\bm Y^n}$.}
\label{fig:pmac-system}
\end{figure}
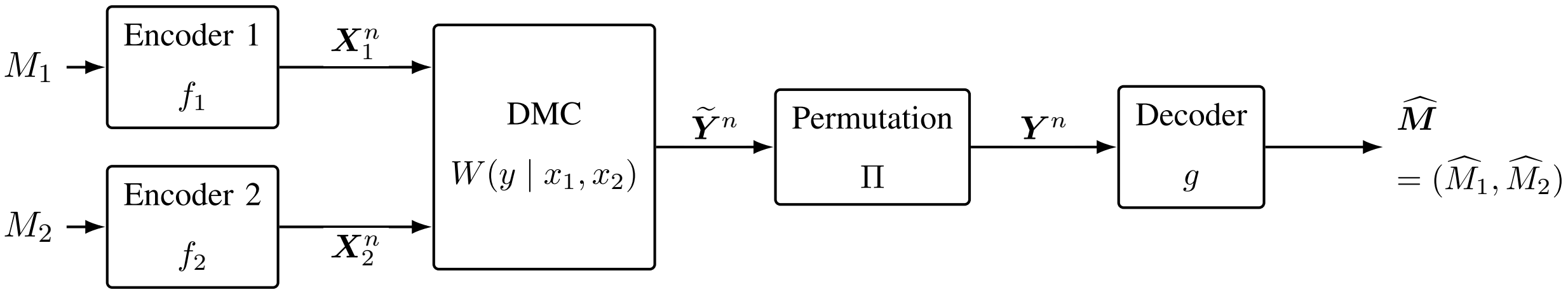

Figure~\ref{fig:pmac-system} shows how the common permutation acts on the MAC output.

The codebooks $\{f_i(m_i):m_i\in\calM_i^{(n)}\}$ and the decoder are public.
To measure reliability, define the maximal
error probability $\textsf{P}_{e,\max}^{(n)}\in[0,1]$ by
\begin{equation}
 \textsf{P}_{e,\max}^{(n)}:=
 \max_{\bm m\in\calM_1^{(n)}\times\calM_2^{(n)}}
 \Pr\{\widehat{\bm M}\ne\bm m\mid \bm M=\bm m\}.
 \label{eq:pe}
\end{equation}
For independent uniform messages, the average joint error probability is
\begin{equation}
 \pe:=\frac{1}{\textsf{M}_1\textsf{M}_2}
 \sum_{\bm m\in\calM_1^{(n)}\times\calM_2^{(n)}}
 \Pr\{\widehat{\bm M}\ne\bm m\mid\bm M=\bm m\}.
 \label{eq:average-joint-error}
\end{equation}
The two error criteria satisfy $\pe\le \textsf{P}_{e,\max}^{(n)}$.

\subsubsection{Independent encoding and decoding distance}
\label{sec:local-encoding-criterion}
\begin{definition}[Deterministic independent encoding]
\label{def:independence}
Each sender selects its entire input word using only its own message, so that
\begin{equation}
 \bm X_1^n=f_1(M_1),\qquad \bm X_2^n=f_2(M_2).
 \label{eq:independence}
\end{equation}
\end{definition}

For deterministic encoders, define the minimum distance between the mean output
types of distinct message pairs by
\begin{equation}
 \textsf{D}_n:=\min_{\bm m\ne\bm m'}
 \|\bc_n(\bm m)-\bc_n(\bm m')\|_\infty.
 \label{eq:implemented-mean-distance}
\end{equation}
Given $\bm M=\bm m$, if
$\|\bm P_{\bm Y^n}-\bc_n(\bm m)\|_\infty<\textsf{D}_n/2$,
then $\bc_n(\bm m)$ is uniquely closest to the observed type.
By Lemma~\ref{lem:concentration-decoding},
$\sqrt n\,\textsf{D}_n\to\infty$ suffices for
$\textsf{P}_{e,\max}^{(n)}\to0$ under nearest-mean decoding.

This motivates maximizing $\textsf{D}_n$ over the two local encoders. Let $\textsf{D}_{\rm ind}^\star(n,\textsf{M}_1,\textsf{M}_2)$ denote the largest
minimum distance achievable under independent encoding.
Substituting~\eqref{eq:actual-mean} into~\eqref{eq:implemented-mean-distance}
gives
\begin{equation*}
 \textsf{D}_{\rm ind}^\star(n,\textsf{M}_1,\textsf{M}_2)
 :=\max_{f_1,f_2}\ \min_{\bm m\ne\bm m'}
 \bigl\|\bP(\bm\rho_{\bm m}-\bm\rho_{\bm m'})\bigr\|_\infty
 \quad\text{subject to } f_i:\calM_i^{(n)}\to\calX_i^n,\quad i=1,2.
 \tag{P}\label{eq:independent-packing}
\end{equation*}

\subsubsection{Achievable rates}
\label{sec:achievable-rates}
Consider codes with $\sqrt n\,\textsf{D}_n\to\infty$.
For large $n$, the open cubes of side $\textsf{D}_n$ centered at the
mean output types are disjoint by~\eqref{eq:implemented-mean-distance}.
They lie in $[-\textsf{D}_n/2,1+\textsf{D}_n/2]^{\NY}$.
Comparing volumes gives
$\textsf{M}_1\textsf{M}_2\le(1+1/\textsf{D}_n)^{\NY}=o(n^{\NY/2})$
since $1/\textsf{D}_n=o(\sqrt n)$.
Thus the conventional rates $\log_2\textsf{M}_i/n$ vanish.
To describe polynomial message growth, we define the rate of sender~$i$
at blocklength $n\ge2$ by
\begin{equation}
 \textsf{R}_i^{(n)}:=\frac{\log_2 \textsf{M}_i}{\log_2 n},
 \qquad i=1,2.
 \label{eq:rate-definition}
\end{equation}

A target rate pair $(\textsf{R}_1,\textsf{R}_2)\in\R_{>0}^2$ is achievable
under a given error criterion if a sequence of codes satisfies
\eqref{eq:independent-encoder-laws},
$\liminf_{n\to\infty}\textsf{R}_i^{(n)}\ge\textsf{R}_i$ for $i=1,2$,
and the corresponding error probability tends to zero.
Let $\mathcal C_{\max}$ and $\mathcal C_{\rm avg}$ denote the closures
of the achievable sets under $\textsf{P}_{e,\max}^{(n)}\to0$ and
$\pe\to0$, respectively. Both definitions permit private randomness
at each encoder. Since $\pe\le\textsf{P}_{e,\max}^{(n)}$ for every code,
$\mathcal C_{\max}\subseteq\mathcal C_{\rm avg}$.

\section{Capacity, Coding Scheme, and Proof Sketches}
\label{sec:scheme-lemmas}

\subsection{Capacity result}
\label{sec:capacity-result}
To bound sender~$i$'s rate, we fix the other sender's word and
identify which changes in the mean output type remain possible.
For $i\in\{1,2\}$, let
$\bm S_i\in\{0,1\}^{\textsf{N}_{\mathcal X_{\bar{i}}}\times\NX}$
map the joint input PMF to the marginal input PMF of sender~$\bar{i}$.
For each fixed $x_{\bar{i}}\in\calX_{\bar{i}}$, the corresponding row of
$\bm S_i$ sums the joint probabilities over all $x_i\in\calX_i$.
Thus,
$\bm S_i\bm\rho_{\bm m}=\bm P_{\bm x_{\bar{i}}^n(m_{\bar{i}})}$. Define
\begin{equation}
 d_i:=\dim(\bP\ker\bm S_i)\quad(i=1,2),
 \qquad d:=\rank\bP-1.
 \label{eq:channel-dimensions}
\end{equation}
Differences of input basis vectors indexed by pairs with the same
$x_{\bar i}$ span $\ker\bm S_i$. Thus $d_i$ is the dimension of
the span of output PMF differences obtained by varying only sender~$i$'s
symbol. When both inputs vary, the corresponding dimension is $d$.
Define the rate region by
\begin{equation}
 \mathcal R:=
 \left\{
 (\textsf{R}_1,\textsf{R}_2)\in\R_{\ge 0}^2
 \;\middle|\;
 \begin{aligned}
  \textsf{R}_1&\le\frac{d_1}{2},\,
  \textsf{R}_2\le\frac{d_2}{2},\,
  \textsf{R}_1+\textsf{R}_2\le\frac{d}{2}
 \end{aligned}
 \right\}.
 \label{eq:rate-region}
\end{equation}

\begin{theorem}\label{cor:capacity}
For a strictly positive two-sender PMAC with independent encoders and
$d_1,d_2\ge1$,
\begin{equation}
 {\mathcal C_{\max}=\mathcal C_{\rm avg}=\mathcal R.}
 \label{eq:capacity}
\end{equation}
\end{theorem}
\noindent The proof is relegated to
Appendix~\proofref{app:proof-capacity}{capacity}.

\subsection{Design and separation of the target output PMFs}
\label{sec:code-construction}
Our main idea is to apply the principle of vector interference
alignment~\cite{CadambeJafar2007} to the space of changes in
the mean output type.
We first identify the output directions that each sender can
induce independently. We then design the input symbol frequencies
so that both senders use a common basis for their shared output
subspace while retaining their respective private directions.
On each shared direction, we use mixed-radix coding to distinguish
the two senders' contributions.
We first choose the target fraction of channel uses for each input pair
and bound the minimum distance between the resulting output PMFs.
Section~\ref{sec:integer-realization} constructs input words of length $n$
and bounds the change in minimum distance due to rounding.
Section~\ref{sec:decoding-rates} proves that the decoding error vanishes.

\subsubsection{Additive structure under time sharing}
To let each sender control its own contribution to the mean output type, we seek functions
$\bc_{i,n}:\calM_i^{(n)}\to\R^{\NY}$, $i\in\{1,2\}$, such that
the mean output type satisfies
\begin{equation}
 \bc_n(m_1,m_2)=\bc_{1,n}(m_1)+\bc_{2,n}(m_2)
 \label{eq:desired-additive-structure}
\end{equation}
for every message pair $(m_1,m_2)$.

We adapt the time-division multiple access (TDMA) schedule
in~\cite[Sec.~IV, Table~II]{LuMakurPAMAC2024}.
A public schedule partitions $[1:n]$ into disjoint intervals
$\textsf{I}_{i,x_{\bar{i}}}$. In each such interval, sender~$\bar{i}$
repeats the prescribed symbol $x_{\bar{i}}\in\calX_{\bar{i}}$,
and the active sender~$i$ selects its symbols using only $m_i$.
For $\bm m=(m_1,m_2)$, the number of occurrences of $(x_1,x_2)\in\calX$ is
\begin{equation}
\thickmuskip=3mu
 \begin{aligned}
 n\rho_{\bm m}(x_1,x_2)
 &=\sum_{t=1}^n \mathds{1}\{(x_{1,t}(m_1),x_{2,t}(m_2))=(x_1,x_2)\}\\
 &\overset{\mathrm{(a)}}{=}
 \sum_{t\in \textsf{I}_{1,x_2}\mathbin{\cup}\, \textsf{I}_{2,x_1}}
 \mathds{1}\!\left\{(x_{1,t}(m_1),x_{2,t}(m_2))=(x_1,x_2)\right\}\\
 &\overset{\mathrm{(b)}}{=}
 \underbrace{\sum_{t\in \textsf{I}_{1,x_2}}\mathds{1}\{x_{1,t}(m_1)=x_1\}}
              _{k_{1,(x_1,x_2)}(m_1)}
 +\underbrace{\sum_{t\in \textsf{I}_{2,x_1}}\mathds{1}\{x_{2,t}(m_2)=x_2\}}
              _{k_{2,(x_1,x_2)}(m_2)},
 \end{aligned}
 \label{eq:disjoint-pair-count}
\end{equation}
where (a) holds because $(x_1,x_2)$ can occur only in
$\textsf{I}_{1,x_2}$ or $\textsf{I}_{2,x_1}$, and (b) counts only
the active sender's symbol because sender~2 repeats $x_2$ in the first
interval and sender~1 repeats $x_1$ in the second.

For sender~$i$, define the vector of counts in its active intervals
and the corresponding fractions of all $n$ channel uses by
\begin{equation}
 \bm k_i(m_i):=\bigl(k_{i,(x_1,x_2)}(m_i)\bigr)_{(x_1,x_2)\in\calX}
 \in\Z_{\ge0}^{\NX},
 \qquad
 \bm w_i^{(n)}(m_i):=\frac{\bm k_i(m_i)}{n}.
 \label{eq:local-fractions}
\end{equation}
Dividing~\eqref{eq:disjoint-pair-count} by $n$ gives
\begin{equation}
 \bm\rho_{\bm m}=\bm w_1^{(n)}(m_1)+\bm w_2^{(n)}(m_2).
 \label{eq:actual-sum}
\end{equation}
Substituting~\eqref{eq:actual-sum} into~\eqref{eq:actual-mean} yields
\begin{equation}
 \bc_n(m_1,m_2)=
 \underbrace{\bP\bm w_1^{(n)}(m_1)}_{\bc_{1,n}(m_1)}
 +\underbrace{\bP\bm w_2^{(n)}(m_2)}_{\bc_{2,n}(m_2)}.
 \label{eq:achieved-additive-structure}
\end{equation}
Thus, TDMA realizes~\eqref{eq:desired-additive-structure} while
satisfying the independent encoding constraint in~\eqref{eq:independence}.

\paragraph*{Real-valued target allocations}
For each message $m_i$ of sender~$i$, we specify
a vector $\bm w_i^\star(m_i)\in\R_{\ge0}^{\NX}$.
The entry $w_{i,(x_1,x_2)}^\star(m_i)$ specifies the target fraction
of all $n$ channel uses in which sender~$i$ is active and the input
pair is $(x_1,x_2)$.
The entries of $n\bm w_i^\star(m_i)$ need not be integers.

For each message pair $\bm m=(m_1,m_2)$, define the
target joint input PMF and the corresponding output mean by
\begin{equation}
 \bm\rho^\star(\bm m):=\bm w_1^\star(m_1)+\bm w_2^\star(m_2),
 \qquad
 \bc^\star(\bm m):=\bP\bm\rho^\star(\bm m).
 \label{eq:ideal-table}
\end{equation}

\paragraph*{Private and shared directions}
The permutation preserves the output type and hides the interval
boundaries. Even with disjoint active intervals, the two contributions
in~\eqref{eq:achieved-additive-structure} can vary along the same output direction.
The matrix $\bP$ maps changes in $\bm w_i^\star$ to changes in the
output mean. On a private direction, one sender selects the coefficient
using a single integer label. On a shared direction, both senders
select labels, and their weighted sum identifies the pair.

\subsubsection{Public schedule and allocation of channel uses to input pairs}
\label{sec:public-schedule}
Let $n_{i,x_{\bar{i}}}:=|\textsf{I}_{i,x_{\bar{i}}}|$ and
$\bm n_i:=(n_{i,x_{\bar{i}}})_{x_{\bar{i}}\in\calX_{\bar{i}}}$.
Sender~1 is active first, followed by sender~2. For each sender~$i$,
we order the intervals $\textsf{I}_{i,x_{\bar{i}}}$ by the symbol
$x_{\bar{i}}$ that sender~$\bar{i}$ repeats.
The interval lengths and this order fix all repeated symbols and
their positions independently of both messages.

Let $\textsf{T}_{i,x_{\bar{i}}}>0$ denote the target fraction of all $n$ channel
uses assigned to $\textsf{I}_{i,x_{\bar{i}}}$ and let $\lambda_i$ denote
the total target fraction assigned to sender~$i$. Thus
\begin{equation}
 \bm{\mathsf{T}}_i:=(\textsf{T}_{i,x_{\bar{i}}})_{x_{\bar{i}}\in\calX_{\bar{i}}},\qquad
 \lambda_i:=\one^\top\bm{\mathsf{T}}_i,\qquad
 \lambda_1+\lambda_2=1.
 \label{eq:schedule-shares}
\end{equation}

For each $x_{\bar{i}}\in\calX_{\bar{i}}$, we have
\[
 [\bm S_i\bm w_i^\star(m_i)]_{x_{\bar{i}}}
 \cmark{a}\sum_{x_i\in\calX_i}w_{i,(x_1,x_2)}^\star(m_i)
 \cmark{b}\textsf{T}_{i,x_{\bar{i}}},
\]
where (a) follows from the definition of $\bm S_i$, and (b) holds
because sender~$\bar{i}$ repeats $x_{\bar{i}}$ throughout
$\textsf{I}_{i,x_{\bar{i}}}$ while sender~$i$ is active.
Therefore, for every $m_i$, we require
\begin{equation}
 \bm w_i^\star(m_i)\ge\zero,\qquad
 \bm S_i\bm w_i^\star(m_i)=\bm{\mathsf{T}}_i.
 \label{eq:constraint-intervals}
\end{equation}
Summing over the intervals gives
\[
 \one^\top\bm w_i^\star(m_i)\cmark{a}\one^\top\bm{\mathsf{T}}_i
 \cmark{b}\lambda_i,\qquad
 \one^\top\bm\rho^\star(\bm m)\cmark{c}\lambda_1+\lambda_2\cmark{d}1,
\]
where (a) follows from~\eqref{eq:constraint-intervals} since each column
of $\bm S_i$ sums to one, (b) uses the definition of $\lambda_i$,
(c) follows from~\eqref{eq:ideal-table}, and (d) follows
from~\eqref{eq:schedule-shares}.

Let $\bm b_i\in\R^{\NX}$ be any fixed solution of
$\bm S_i\bm b_i=\bm{\mathsf{T}}_i$.
For each $m_i$, define
$\bm u_i(m_i):=\bm w_i^\star(m_i)-\bm b_i$.
The equality in~\eqref{eq:constraint-intervals} holds if and only if
$\bm u_i(m_i)\in\ker\bm S_i$. Thus,~\eqref{eq:constraint-intervals}
is equivalent to
\begin{equation}
 \bm w_i^\star(m_i)=\bm b_i+\bm u_i(m_i),\qquad
 \bm u_i(m_i)\in\ker\bm S_i,\qquad
 \bm u_i(m_i)\ge-\bm b_i.
 \label{eq:affine-allocation}
\end{equation}

\subsubsection{Design of the target allocations}
\label{sec:direct-design}
\paragraph*{1. Choose the target interval fractions}
Fix the public fractions in~\eqref{eq:schedule-shares} independently
of $n$ and both messages. For example, for given $\lambda_1,\lambda_2>0$
with $\lambda_1+\lambda_2=1$, the uniform choice is
\begin{equation}
 \textsf{T}_{i,x_{\bar{i}}}=\frac{\lambda_i}{\textsf{N}_{\mathcal X_{\bar{i}}}},
 \qquad x_{\bar{i}}\in\calX_{\bar{i}},\quad i=1,2.
 \label{eq:budgets}
\end{equation}

\paragraph*{2. Construct a strictly positive particular solution}
\label{sec:normalization}
With the input pairs $(x_1,x_2)\in\calX$ ordered lexicographically
and $x_2$ varying fastest, the matrices $\bm S_1$ and $\bm S_2$ are
\begin{equation}
 \bm S_1=\one_{\textsf{N}_{\mathcal X_1}}^\top
 \otimes\Id_{\textsf{N}_{\mathcal X_2}},\qquad
 \bm S_2=\Id_{\textsf{N}_{\mathcal X_1}}
 \otimes\one_{\textsf{N}_{\mathcal X_2}}^\top.
 \label{eq:group-sum-kronecker}
\end{equation}

To construct $\bm b_i$ in~\eqref{eq:affine-allocation}, divide
$\textsf{T}_{i,x_{\bar{i}}}$ equally among the $\textsf{N}_{\mathcal X_i}$
symbols of sender~$i$. For each $(x_1,x_2)\in\calX$, this gives
\begin{equation}
 b_{i,(x_1,x_2)}:=\frac{\textsf{T}_{i,x_{\bar{i}}}}{\textsf{N}_{\mathcal X_i}},
 \qquad
 \bm b_i=\frac{\bm S_i^\top\bm{\mathsf{T}}_i}{\textsf{N}_{\mathcal X_i}}.
 \label{eq:reference}
\end{equation}
Since $\textsf{T}_{i,x_{\bar{i}}}>0$ for every $x_{\bar{i}}$,
$\bm b_i>\zero$. Each row of $\bm S_i$ has $\textsf{N}_{\mathcal X_i}$
ones, and distinct rows have disjoint supports. Hence
$\bm S_i\bm S_i^\top=\textsf{N}_{\mathcal X_i}\Id_{\textsf{N}_{\mathcal X_{\bar{i}}}}$.
It follows from~\eqref{eq:reference} that
$\bm S_i\bm b_i=\bm{\mathsf{T}}_i$ and $\one_{\NX}^\top\bm b_i=\lambda_i$.

\paragraph*{3. Select output directions and find their input preimages}
By~\eqref{eq:affine-allocation}, a change $\bm u_i(m_i)$ in sender~$i$'s
allocation changes the output mean by $\bP\bm u_i(m_i)$. Since $\bm b_i>\zero$,
we can scale any vector in $\ker\bm S_i$ to keep the allocation nonnegative.
We therefore define the individual and joint subspaces of changes
in the output mean by
\begin{equation}
 \mathcal V_i:=\bP\ker\bm S_i\subseteq\R^{\NY},\qquad
 \mathcal V:=\mathcal V_1+\mathcal V_2 .
 \label{eq:capacity-dimensions}
\end{equation}
The shared subspace $\mathcal H$ consists of the directions available
to both senders. We take its orthogonal complement within $\mathcal V_i$
as sender~$i$'s private subspace $\mathcal D_i$. Thus
\begin{equation}
 \mathcal H:=\mathcal V_1\cap\mathcal V_2,\qquad
 \mathcal D_i:=\mathcal V_i\cap\mathcal H^\perp,\qquad
 h:=\dim\mathcal H,\qquad p_i:=\dim\mathcal D_i .
 \label{eq:private-shared-levels}
\end{equation}
Choose matrices $\bm H\in\R^{\NY\times h}$ and
$\bm U_i\in\R^{\NY\times p_i}$ with orthonormal columns spanning
$\mathcal H$ and $\mathcal D_i$, respectively. Then
\begin{equation}
 \mathcal V_i=\col\bm U_i\oplus\col\bm H,\qquad
 d_i=p_i+h .
 \label{eq:output-bases}
\end{equation}
The two private spaces need not be orthogonal to each other.
A zero-dimensional subspace contributes no basis vectors.

For each column $\bm y$ of $[\,\bm U_i\ \bm H\,]$, choose one vector
$\bm z\in\R^{\NX}$ with $\bm S_i\bm z=\zero$ and $\bP\bm z=\bm y$.
Such a vector exists by~\eqref{eq:capacity-dimensions}.
Collect these $d_i$ preimages in the same column order to obtain
\begin{equation}
 \bm Z_i\in\R^{\NX\times d_i},\qquad
 \bm S_i\bm Z_i=\zero,\qquad
 \bP\bm Z_i=[\,\bm U_i\ \bm H\,].
 \label{eq:ordered-basis}
\end{equation}
The condition $\bm S_i\bm Z_i=\zero$ preserves the total allocation in each
interval. The columns of $\bP\bm Z_i$ give the chosen output directions.
The two senders may use different preimages of the same column of $\bm H$.

\paragraph*{4. Construct the private and shared coefficient grids}
Let $\bm\xi_i(m_i)\in\R^{p_i}$ and $\bm\zeta_i(m_i)\in\R^h$ be
the private and shared coefficients selected by sender~$i$.
Suppressing $m_i$, set
\begin{equation}
 \bm t_i:=\begin{bmatrix}\bm\xi_i\\ \bm\zeta_i\end{bmatrix}\in\R^{d_i},
 \qquad
 \bm w_i^\star=\bm b_i+\bm Z_i\bm t_i.
 \label{eq:scaled-allocation}
\end{equation}
Let $\bc_0:=\bP(\bm b_1+\bm b_2)$ denote the output mean when all coefficients are zero.
Substituting~\eqref{eq:ordered-basis} and~\eqref{eq:scaled-allocation}
into~\eqref{eq:ideal-table} gives
\begin{equation}
 \bc^\star(\bm m)=\bc_0+
 \bm U_1\bm\xi_1+\bm U_2\bm\xi_2+
          \bm H(\bm\zeta_1+\bm\zeta_2).
 \label{eq:mean-from-private-shared}
\end{equation}

For a common amplitude $\eta>0$, restrict all private and shared
coefficients to $[-\eta,\eta]$. To ensure $\bm w_i^\star\ge\zero$,
choose $\eta$ independently of $n$ such that
\begin{equation}
 \eta\sum_{k=1}^{p_i+h}|[\bm Z_i]_{u,k}|\le b_{i,u},
 \qquad i\in\{1,2\},\quad u\in[1:\NX].
 \label{eq:eta-choice}
\end{equation}
Such an $\eta$ exists since $\bm b_i>\zero$ and $\bm Z_i$ is fixed.
By~\eqref{eq:scaled-allocation} and~\eqref{eq:eta-choice},
$|w_{i,u}^\star-b_{i,u}|\le b_{i,u}$. Thus $\bm w_i^\star\ge\zero$,
and $\bm S_i\bm w_i^\star=\bm{\mathsf{T}}_i$ follows from~\eqref{eq:ordered-basis}.

For a target rate pair $(\textsf{R}_1,\textsf{R}_2)$ in the interior of
$\mathcal R$, choose $a_i,\beta_i\ge0$ as in~\eqref{eq:target-grid-exponents}
of Appendix~\ref{app:rate-proof}. These exponents determine how the number
of labels grows with $n$ on private and shared directions, respectively.
For $\alpha\ge0$ and $n\ge2$, define
\begin{equation}
 \textsf{J}_\alpha(n):=\lfloor n^\alpha\rfloor.
 \label{eq:grid-function}
\end{equation}
For a nonnegative integer $\textsf{J}$, the labels $-\textsf{J},\ldots,\textsf{J}$ give a
sender $2\textsf{J}+1$ choices. For sender~$i$'s private and shared directions,
respectively, define the maximum absolute label values by
\begin{equation}
 \textsf{J}^{\rm p}_{i,k}:=\textsf{J}_{a_i}(n)\quad(1\le k\le p_i),\qquad
 \textsf{J}^{\rm h}_{i,k}:=\textsf{J}_{\beta_i}(n)\quad(1\le k\le h).
 \label{eq:boundary-ranges}
\end{equation}
These choices are public. More generally, if $\textsf{J}=0$ on a direction,
the sender can use only the label $0$ there. To send more than one
message, the sender needs at least one direction with $\textsf{J}>0$.

Let $\bm\ell_i:=(\ell_{i,k})_{k=1}^{p_i}$ and $\bm j_i:=(j_{i,k})_{k=1}^{h}$
list sender~$i$'s labels on the private and shared directions, respectively.
The set of admissible pairs of vectors is
\begin{equation}
 \mathcal L_i:=
 \left\{(\bm\ell_i,\bm j_i)\in\Z^{p_i}\times\Z^h
 \,\middle|\,
 \begin{aligned}
  |\ell_{i,k}|&\le\textsf{J}^{\rm p}_{i,k},\quad \forall k\in[1:p_i],\\
  |j_{i,k}|&\le\textsf{J}^{\rm h}_{i,k},\quad \forall k\in[1:h]
 \end{aligned}
 \right\}.
 \label{eq:message-tuples}
\end{equation}
We order $\mathcal L_i$ lexicographically by $\bm\ell_i$ and then
$\bm j_i$. Message~$m_i$ selects the $m_i$th pair, which we denote by
\begin{equation}
 (\bm\ell_i(m_i),\bm j_i(m_i)):=\mathcal L_i[m_i]\in\mathcal L_i,
 \qquad m_i\in[1:|\mathcal L_i|].
 \label{eq:label-index}
\end{equation}
The number of messages is
\begin{equation}
 \textsf{M}_i\cmark{a}|\mathcal L_i|
 \cmark{b}\prod_{k=1}^{p_i}(2\textsf{J}^{\rm p}_{i,k}+1)
           \prod_{k=1}^h(2\textsf{J}^{\rm h}_{i,k}+1),
 \label{eq:message-sizes}
\end{equation}
where (a) follows from~\eqref{eq:label-index}, and (b) holds because
every combination of labels is allowed in~\eqref{eq:message-tuples}.
We suppress the dependence of $\ell_{i,k}$ and $j_{i,k}$ on $m_i$.
For each private direction $k\in[1:p_i]$, set
\begin{equation}
 \xi_{i,k}(m_i):=
 \begin{cases}\eta\ell_{i,k}/\textsf{J}^{\rm p}_{i,k},&\textsf{J}^{\rm p}_{i,k}>0,\\
 0,&\textsf{J}^{\rm p}_{i,k}=0.
 \end{cases}
 \label{eq:private-label}
\end{equation}

On each shared direction $k\in[1:h]$, sender~$i$ has
$\textsf{B}_{i,k}:=2\textsf{J}^{\rm h}_{i,k}+1$ labels.
We adapt the mixed-radix mapping in~\cite[Eqs.~(23)--(25)]{LuMakurPAMAC2024}
so that $\zeta_{1,k}(m_1)+\zeta_{2,k}(m_2)$ identifies $(j_{1,k},j_{2,k})$.

For fixed $j_{2,k}$, the sum $j_{1,k}+\textsf{B}_{1,k}j_{2,k}$ takes
$\textsf{B}_{1,k}$ consecutive integer values. Increasing $j_{2,k}$ by one
shifts this range by exactly $\textsf{B}_{1,k}$, so the ranges do not overlap.
The largest absolute value of the sum is
\begin{equation}
 \textsf{L}_k:=\max_{j_{1,k},j_{2,k}}
 \bigl|j_{1,k}+\textsf{B}_{1,k}j_{2,k}\bigr|
 \cmark{a}\textsf{J}^{\rm h}_{1,k}
 +\textsf{B}_{1,k}\textsf{J}^{\rm h}_{2,k}
 \cmark{b}\frac{\textsf{B}_{1,k}\textsf{B}_{2,k}-1}{2},
 \label{eq:radix}
\end{equation}
where (a) follows by choosing $j_{i,k}=\textsf{J}^{\rm h}_{i,k}$ for
both senders, and (b) uses the definition of $\textsf{B}_{i,k}$.
For $\textsf{L}_k>0$, each sender scales its term by $\eta/\textsf{L}_k$ to obtain
\begin{equation}
 \zeta_{1,k}(m_1):=\frac{\eta}{\textsf{L}_k}j_{1,k},\qquad
 \zeta_{2,k}(m_2):=\frac{\eta \textsf{B}_{1,k}}{\textsf{L}_k}j_{2,k}.
 \label{eq:mixed-radix-map}
\end{equation}
By~\eqref{eq:radix}, $|\zeta_{1,k}(m_1)|+|\zeta_{2,k}(m_2)|\le\eta$.
If $\textsf{L}_k=0$, both senders have only the label $0$ and set their coefficients to zero.

\subsubsection{Minimum distance between target output PMFs}
\label{sec:target-separation}
For $\textsf{L}_k>0$, the sum $\zeta_{1,k}(m_1)+\zeta_{2,k}(m_2)$ takes
$2\textsf{L}_k+1$ equally spaced values in $[-\eta,\eta]$, with spacing $\eta/\textsf{L}_k$.
To measure the separation of the target PMFs in~\eqref{eq:ideal-table}, define
\begin{equation}
 \textsf{D}_n^\star:=
 \min_{\bm m\ne\bm m'}
 \|\bc^\star(\bm m)-\bc^\star(\bm m')\|_\infty.
 \label{eq:target-mean-distance}
\end{equation}
To bound $\textsf{D}_n^\star$ in terms of the grid spacing,
collect the private coefficients and the sums of the shared
coefficients in a single vector. Define
\begin{equation}
 \bm G:=[\,\bm U_1\ \bm U_2\ \bm H\,]
 \in\R^{\NY\times(p_1+p_2+h)},\qquad
 \bm v(\bm m):=
 \begin{bmatrix}
  \bm\xi_1(m_1)\\
  \bm\xi_2(m_2)\\
  \bm\zeta_1(m_1)+\bm\zeta_2(m_2)
 \end{bmatrix}
 \in\R^{p_1+p_2+h}.
 \label{eq:stacked-map}
\end{equation}
Then~\eqref{eq:mean-from-private-shared} becomes
\begin{equation}
 \bc^\star(\bm m)=\bc_0+\bm G\bm v(\bm m).
 \label{eq:target-mean-map}
\end{equation}

\begin{lemma}\label{thm:geometry}\label{lem:private-shared}
The matrix $\bm G$ has full column rank, and
\begin{equation}
 d_i=p_i+h\quad(i=1,2),\qquad
  d=p_1+p_2+h=d_1+d_2-h=\rank\bP-1.
 \label{eq:total-direction-count}
\end{equation}
\end{lemma}
\noindent The proof is relegated to Appendix~\proofref{app:private-shared-proof}{private-shared}.

By Lemma~\ref{lem:private-shared}, distinct coefficient vectors give
distinct target output PMFs. If $\textsf{J}^{\rm p}_{i,k}>0$, adjacent
values of $\xi_{i,k}$ differ by $\eta/\textsf{J}^{\rm p}_{i,k}$.
To find the smallest spacing across all directions, define
\begin{equation}
 \Gamma_n:=\max\bigl(\{1\}\cup
 \{\textsf{J}^{\rm p}_{i,k}:i=1,2,\ k\in[1:p_i]\}\cup
 \{\textsf{L}_k:k\in[1:h]\}\bigr).
 \label{eq:uniform-spacing}
\end{equation}
Suppose $h>0$. By~\eqref{eq:boundary-ranges}, sender~$i$ has the same
number of labels, $2\textsf{J}_{\beta_i}(n)+1$, on every shared direction.
For each $k\in[1:h]$,
\begin{equation}
 \begin{aligned}
 \textsf{L}_k
 &\cmark{a}
 \textsf{J}^{\rm h}_{1,k}
 +\textsf{B}_{1,k}\textsf{J}^{\rm h}_{2,k}\cmark{b}
 \textsf{J}^{\rm h}_{1,k}
 +\bigl(2\textsf{J}^{\rm h}_{1,k}+1\bigr)
 \textsf{J}^{\rm h}_{2,k}\\
 &\cmark{c}
 \textsf{J}_{\beta_1}(n)
 +\bigl(2\textsf{J}_{\beta_1}(n)+1\bigr)
 \textsf{J}_{\beta_2}(n)\cmark{d}
 \textsf{J}_{\beta_1}(n)+\textsf{J}_{\beta_2}(n)
 +2\textsf{J}_{\beta_1}(n)\textsf{J}_{\beta_2}(n),
 \end{aligned}
 \label{eq:gamma-grid}
\end{equation}
where (a) follows from~\eqref{eq:radix}, (b) uses
$\textsf{B}_{1,k}=2\textsf{J}^{\rm h}_{1,k}+1$,
(c) follows from~\eqref{eq:boundary-ranges}, and (d) expands the product.
When $\textsf{L}_k>0$, its value does not depend on $k$, so the spacing
$\eta/\textsf{L}_k$ is the same on every shared direction.

Let $\sigma_{\min}(\bm G)$ be the smallest singular value of $\bm G$
and set $\kappa:=\sigma_{\min}(\bm G)/\sqrt{\NY}>0$. 

\begin{lemma}\label{lem:ideal-distance}
For the target output PMFs in~\eqref{eq:target-mean-map},
\begin{equation}
 \textsf{D}_n^\star
 \ge\kappa\min_{\bm m\ne\bm m'}\|\bm v(\bm m)-\bm v(\bm m')\|_\infty
 =\frac{\kappa\eta}{\Gamma_n}.
 \label{eq:distance-lemma}
\end{equation}
\end{lemma}
\noindent The proof is relegated to Appendix~\proofref{app:distance-proof}{ideal-distance}.

\subsection{Integer symbol counts and independent encoding}
\label{sec:integer-realization}
\subsubsection{Completion of the codebooks}
Steps~1--4 specify the target PMFs. Steps~5 and~6 round the interval
lengths and symbol counts to construct deterministic codewords.
\paragraph*{5. Fix the interval lengths and the symbols each sender repeats}

We round the entries of a nonnegative vector $\bm x=(x_j)_j$ to
integers with a prescribed sum $\textsf{N}\in
\{\lfloor\sum_j x_j\rfloor,\lceil\sum_j x_j\rceil\}$.
First round each $x_j$ down. Then add one to each of the
$\textsf{N}-\sum_j\lfloor x_j\rfloor$ entries with the largest fractional
parts, breaking ties in the prescribed order.
Denote the resulting vector by $\mathcal R_{\textsf{N}}(\bm x)$.

Applying the rounding rule in the public order with prescribed sum $n$ gives
\begin{equation}
 (n_{i,x_{\bar{i}}})_{i,x_{\bar{i}}}:=\mathcal R_n\bigl((n\textsf{T}_{i,x_{\bar{i}}})_{i,x_{\bar{i}}}\bigr),
 \qquad \sum_{i,x_{\bar{i}}}n_{i,x_{\bar{i}}}=n.
 \label{eq:all-active-schedule}
\end{equation}
Sender~2 repeats $x_2$ throughout $\textsf{I}_{1,x_2}$, and sender~1
repeats $x_1$ throughout $\textsf{I}_{2,x_1}$.
Both the positions and the repeated symbols are fixed before
either sender chooses a message.

\paragraph*{6. Construct the codewords and tabulate the mean output types}
Each sender constructs one codeword per message as described below.
For each message pair $\bm m$, the receiver uses~\eqref{eq:actual-mean}
to compute and store $\bc_n(\bm m)$ from the corresponding codewords.

\subsubsection{Encoder}
\label{sec:implementation}
Sender~$i$ uses only its own message and the public code design.

\paragraph*{1. Map $m_i$ to private and shared coefficients}
Read the labels in~\eqref{eq:label-index} and compute
$\bm\xi_i(m_i)$ and $\bm\zeta_i(m_i)$
using~\eqref{eq:private-label} and~\eqref{eq:mixed-radix-map}.

\paragraph*{2. Compute the target allocation}
Substitute these coefficients into~\eqref{eq:scaled-allocation}
to obtain $\bm t_i(m_i)$ and $\bm w_i^\star(m_i)$.

\paragraph*{3. Assign integer symbol counts}
In $\textsf{I}_{i,x_{\bar{i}}}$, sender~$\bar{i}$ repeats $x_{\bar{i}}$.
Order the input pairs by $x_i\in\calX_i$.
To make the counts for message $m_i$ sum to the prescribed interval
length $n_{i,x_{\bar{i}}}$, set
\begin{equation}
 \bigl(k_{i,(x_1,x_2)}(m_i)\bigr)_{x_i\in\calX_i}
 :=\mathcal R_{n_{i,x_{\bar{i}}}}\bigl((n w^\star_{i,(x_1,x_2)}(m_i))_{x_i\in\calX_i}\bigr).
 \label{eq:scheduled-packing}
\end{equation}
By~\eqref{eq:constraint-intervals}, the target counts in this interval
sum to $n\textsf{T}_{i,x_{\bar{i}}}$. By~\eqref{eq:all-active-schedule},
$n_{i,x_{\bar{i}}}\in\{\lfloor n\textsf{T}_{i,x_{\bar{i}}}\rfloor,\lceil n\textsf{T}_{i,x_{\bar{i}}}\rceil\}$.
Thus, for each message $m_i$, rounding gives
$\bm k_i(m_i)\in\Z_{\ge0}^{\NX}$ with $\bm S_i\bm k_i(m_i)=\bm n_i$.

\paragraph*{4. Form the input words}
Let $x_i^k$ denote $k$ consecutive copies of $x_i\in\calX_i$, with
$x_i^0$ the empty word. Let $\Vert$ denote concatenation in alphabet order.
Recall that sender~$\bar{i}$ repeats $x_{\bar{i}}$ for
$n_{i,x_{\bar{i}}}$ channel uses while sender~$i$ is active.
The resulting input words are
\begin{equation}
 \begin{aligned}
 f_1(m_1)
 &=\underbrace{\mathop{\Vert}_{x_2\in\calX_2}
    \Bigl(\mathop{\Vert}_{x_1\in\calX_1} {x_1}^{k_{1,(x_1,x_2)}(m_1)}\Bigr)}
    _{\text{active, determined by }m_1}
 \ \Vert\
 \underbrace{\mathop{\Vert}_{x_1\in\calX_1} {x_1}^{n_{2,x_1}}}
    _{\text{prescribed suffix}},\\[4pt]
 f_2(m_2)
 &=\underbrace{\mathop{\Vert}_{x_2\in\calX_2} {x_2}^{n_{1,x_2}}}
    _{\text{prescribed prefix}}
 \ \Vert\
 \underbrace{\mathop{\Vert}_{x_1\in\calX_1}
    \Bigl(\mathop{\Vert}_{x_2\in\calX_2} {x_2}^{k_{2,(x_1,x_2)}(m_2)}\Bigr)}
    _{\text{active, determined by }m_2}.
 \end{aligned}
 \label{eq:transmitted-word}
\end{equation}
In~\eqref{eq:transmitted-word}, the schedule fixes the positions and values
of the repeated symbols. Sender~$i$ fills the other positions in alphabet
order using $\bm k_i(m_i)$. Thus $f_i(m_i)$ does not depend on $m_{\bar{i}}$,
as required by~\eqref{eq:independence}.
By~\eqref{eq:disjoint-pair-count} and~\eqref{eq:actual-mean},
\begin{equation}
 \bc_n(\bm m)=\frac1n\bP\bigl(\bm k_1(m_1)+\bm k_2(m_2)\bigr).
 \label{eq:exact-coefficients}
\end{equation}

Table~\ref{tab:local-words} illustrates~\eqref{eq:transmitted-word}
for $\calX_1=\{0,1\}$, $\calX_2=\{0,1,2\}$,
$\bm n_1=(4,4,4)^\top$ and $\bm n_2=(6,6)^\top$.
\begin{table}[H]
\centering
\caption{Codewords for $n=24$ under the public TDMA schedule}
\label{tab:local-words}
\small
\renewcommand{\arraystretch}{1.15}
\begin{tabular*}{.94\linewidth}{@{\extracolsep{\fill}}cccccc@{}}
\toprule
 & & \multicolumn{2}{c}{Sender 1} & \multicolumn{2}{c}{Sender 2}\\
\cmidrule(lr){3-4}\cmidrule(lr){5-6}
Time interval & Channel uses & $f_1(1)$ & $f_1(2)$ & $f_2(1)$ & $f_2(2)$\\
\midrule
$\textsf{I}_{1,0}$ & $1$--$4$   & $\mathbf{0001}$ & $\mathbf{0111}$ & $0000$ & $0000$\\
$\textsf{I}_{1,1}$ & $5$--$8$   & $\mathbf{0011}$ & $\mathbf{0011}$ & $1111$ & $1111$\\
$\textsf{I}_{1,2}$ & $9$--$12$  & $\mathbf{0011}$ & $\mathbf{0011}$ & $2222$ & $2222$\\
\midrule
$\textsf{I}_{2,0}$ & $13$--$18$ & $000000$ & $000000$ & $\mathbf{000022}$ & $\mathbf{002222}$\\
$\textsf{I}_{2,1}$ & $19$--$24$ & $111111$ & $111111$ & $\mathbf{001122}$ & $\mathbf{001122}$\\
\bottomrule
\end{tabular*}
\par\smallskip
Each column $f_i(m_i)$ gives one codeword from top to bottom.
Bold entries show the active sender's symbols.
\end{table}
Changing $m_1$ affects only the first four symbols of $f_1(m_1)$
and leaves $f_2(m_2)$ unchanged.

\subsubsection{Effect of rounding on the minimum distance}
The actual output means in~\eqref{eq:exact-coefficients} may differ
from the target PMFs in~\eqref{eq:ideal-table}.
The following bounds on the rounding error hold for every message pair.

\begin{lemma}\label{lem:rounding}
For the interval lengths in~\eqref{eq:all-active-schedule}
and the counts in~\eqref{eq:scheduled-packing},
\begin{equation}
 \max_{\bm m}\|\bc_n(\bm m)-\bc^\star(\bm m)\|_\infty
 \le\frac{\NX}{n},\qquad
 \bigl|\textsf{D}_n-\textsf{D}_n^\star\bigr|\le\frac{2\NX}{n}.
 \label{eq:rounding-transfer}
\end{equation}
\end{lemma}
\noindent The proof is relegated to Appendix~\proofref{app:rounding-proof}{local-counts}.

\subsection{Decoding, reliability, and achievable rates}
\label{sec:decoding-rates}
\begin{samepage}
\subsubsection{Nearest-mean decoding}
\label{sec:type-decoding-rule}
For each candidate message pair $\bm m$, the receiver computes
$\bc_n(\bm m)$ from the corresponding codewords using~\eqref{eq:exact-coefficients}.
Given the observed type $\bm P_{\bm Y^n}$, the receiver selects
\begin{equation}
 \widehat{\bm M}\in
 \operatorname*{arg\,min}_{\bm m\in
 \calM_1^{(n)}\times\calM_2^{(n)}}
 \|\bm P_{\bm Y^n}-\bc_n(\bm m)\|_\infty.
 \label{eq:nearest-mean-decoder}
\end{equation}
Ties are resolved in lexicographic order.
\end{samepage}

\subsubsection{Type concentration and decoding error}
A decoding error can occur only if the observed type differs from the mean
for the transmitted message pair by at least $\textsf{D}_n/2$ in the
$\ell_\infty$ norm.

\begin{lemma}\label{lem:concentration-decoding}
For every deterministic code, message pair $\bm m$, and $\delta>0$,
\begin{equation}
 \Pr\{\|\bm P_{\bm Y^n}-\bc_n(\bm m)\|_\infty\ge\delta
 \mid\bm M=\bm m\}
 \le\min\!\left\{1,\frac{\NY}{4n\delta^2}\right\}.
 \label{eq:concentration-statement}
\end{equation}
For $\textsf{D}_n>0$, nearest-mean decoding
in~\eqref{eq:nearest-mean-decoder} satisfies
\begin{equation}
 \pe\le\textsf{P}_{e,\max}^{(n)}
 \le\min\!\left\{1,\frac{\NY}{n\textsf{D}_n^2}\right\}.
 \label{eq:error-statement}
\end{equation}
\end{lemma}
\noindent The proof is relegated to Appendix~\proofref{sec:full-observation-bounds}{concentration-decoding}.

\subsubsection{Achievable rates}
By~\eqref{eq:error-statement}, it suffices to have
$\sqrt n\,\textsf{D}_n\to\infty$. The minimum distance after rounding satisfies
\[
 \textsf{D}_n\overset{\mathrm{(a)}}{\ge}\textsf{D}_n^\star-\frac{2\NX}{n}
 \overset{\mathrm{(b)}}{\ge}\frac{\kappa\eta}{\Gamma_n}-\frac{2\NX}{n},
\]
where (a) follows from~\eqref{eq:rounding-transfer}, and (b) follows
from~\eqref{eq:distance-lemma}.

By~\eqref{eq:message-sizes}, more labels increase the rates but can
also increase $\Gamma_n$ and reduce the guaranteed separation.
We choose $a_i$ and $\beta_i$ to attain the target rates while
keeping $\Gamma_n=o(\sqrt n)$.

\begin{proposition}\label{prop:achievable-growth}
For every interior point $(\textsf{R}_1,\textsf{R}_2)$
of $\mathcal R$ in~\eqref{eq:rate-region}, there exist exponents $a_i,\beta_i\ge0$ in
\eqref{eq:boundary-ranges} such that the code in
Section~\ref{sec:integer-realization} with nearest-mean decoding satisfies
\begin{equation}
 \textsf{R}_i^{(n)}\to\textsf{R}_i\quad(i=1,2),\qquad
 \Gamma_n=o(\sqrt n),\qquad
 \sqrt n\,\textsf{D}_n\to\infty,\qquad
 \textsf{P}_{e,\max}^{(n)}\to0.
 \label{eq:ideal-limits}
\end{equation}
\end{proposition}
\noindent The proof is relegated to Appendix~\proofref{app:rate-proof}{achievable-growth}.

\begin{samepage}
\begin{remark}\label{rem:k-senders}
The proposed scheme extends to any fixed number $\textsf{K}\ge2$
of senders. To let each sender vary the mean output type independently,
we reserve a fixed positive fraction of the block for each sender~$i$
and each tuple of symbols repeated by the other senders.
Let $d_i$ denote the dimension of the span of differences between
conditional output PMFs for input tuples that differ only in
sender~$i$'s symbol. As in~\eqref{eq:ordered-basis}, we choose input
perturbations that preserve the interval lengths and realize an
orthonormal basis of this span. If $d_i=0$, sender~$i$ transmits
a fixed word and carries no message.

When the output subspaces are not linearly independent,
the changes in the mean output type induced by different
senders can cancel. To prevent such cancellation, we assign
successively finer coefficient grids to the senders.
Each grid spacing dominates the combined shift from all finer
grids. Even the finest spacing is asymptotically larger than
$n^{-1/2}$. Thus, nearest-mean decoding achieves vanishing
maximal error probability after rounding.
\end{remark}
\end{samepage}

\subsection{Converse}
\label{sec:converse-result}\label{app:converse-lemma-statements}
Consider a sequence of codes with independent encoders for which the
average error probability $\pe$ in~\eqref{eq:average-joint-error} tends to zero.
For $\emptyset\ne\mathcal S\subseteq\{1,2\}$, let
$\mathcal S^c:=\{1,2\}\setminus\mathcal S$,
$\bm X_{\mathcal S}^n:=(\bm X_i^n)_{i\in\mathcal S}$, and
$\textsf{R}_{\mathcal S}^{(n)}:=\sum_{i\in\mathcal S}\textsf{R}_i^{(n)}$.
To bound $\textsf{R}_{\mathcal S}^{(n)}$, reveal the input words of the senders
outside $\mathcal S$ to the receiver. Let
\begin{equation*}
 G:=\bm X_{\mathcal S^c}^n,\qquad
 X:=\bm X_{\mathcal S}^n,\qquad
 V:=(\bm X_1^n,\bm X_2^n).
 \tag{G}\label{eq:converse-side-information}
\end{equation*}
For the individual rate $\textsf{R}_i$, $G=\bm X_{\bar{i}}^n$ is the input word of sender~$\bar{i}$.
For the sum rate, $G$ is the empty tuple.
Let $\mathcal V_{\mathcal S}:=\sum_{i\in\mathcal S}\mathcal V_i$ and
$d_{\mathcal S}:=\dim\mathcal V_{\mathcal S}$.
By~\eqref{eq:capacity-dimensions} and Lemma~\ref{thm:geometry},
$d_{\{i\}}=d_i$ and $d_{\{1,2\}}=d$.
Let $m:=\NY-1$ and define the random count $N_y:=N(y\mid\bm Y^n)$ for $y\in\calY$.
Let $\bm N:=(N_y)_{y=1}^m$. These $m$ counts determine the last count $N_{\NY}=n-\sum_{y=1}^m N_y$.

For $n\ge2$, we have
\begin{equation}
 \textsf{R}_{\mathcal S}^{(n)}
 \cmark{a}\frac{\sum_{i\in\mathcal S}\log_2\textsf{M}_i}{\log_2n}
 \lmark{b}\pe \textsf{R}_{\mathcal S}^{(n)}
    +\frac{1+I(\bm X_{\mathcal S}^n;\bm N\mid\bm X_{\mathcal S^c}^n)}{\log_2 n},
 \label{eq:converse-count-definition}
\end{equation}
where (a) uses~\eqref{eq:rate-definition}, and (b) follows from Fano's inequality
and Lemma~\ref{lem:type-sufficiency} as shown in~\eqref{eq:fano-count-target}
and~\eqref{eq:joint-fano} of Appendix~\ref{app:converse-full}.
The mutual information in~\eqref{eq:converse-count-definition} satisfies
\begin{equation}
 I(\bm X_{\mathcal S}^n;\bm N\mid\bm X_{\mathcal S^c}^n)
 \cmark{a}I(X;\bm N\mid G)
 =H(\bm N\mid G)-H(\bm N\mid X,G)
 \cmark{b}H(\bm N\mid G)-H(\bm N\mid V),
 \label{eq:converse-entropy-split}
\end{equation}
where (a) uses~\eqref{eq:converse-side-information}, and (b) holds because $(X,G)$ and $V$
specify the same two input words.
Lemma~\ref{lem:covrank} bounds $H(\bm N\mid G)$ from above.
Lemma~\ref{lem:count-entropy-lower} bounds $H(\bm N\mid V=v)$ from
below for every $v\in\supp V$.

For fixed $G=g$, the channel noise contributes at most $n$ to
the variance in each unit direction. Since the conditional mean
varies in at most $d_{\mathcal S}$ independent directions, at most
$d_{\mathcal S}$ covariance eigenvalues can grow faster than linearly in $n$.
Let $\textsf{C}_m:=\tfrac m2\log_2(6\pi e)$.

\begin{lemma}\label{lem:covrank}
For any joint input distribution, $n\ge1$, and $\emptyset\ne\mathcal S\subseteq\{1,2\}$,
\begin{equation}
 H(\bm N\mid G)\le\frac{m+d_{\mathcal S}}{2}\log_2 n+\textsf{C}_m.
 \label{eq:covrank-entropy}
\end{equation}
\end{lemma}
\noindent The proof is relegated to Appendix~\proofref{app:proof-covrank}{covrank}.

To lower-bound $H(\bm N\mid V=v)$, we adapt the argument
in~\cite[Eqs.~(49)--(55)]{Makur2020} by selecting a most frequent
input pair. It occurs at least $n/\NX$ times and yields independent
outputs with a common PMF. To keep the converse self-contained,
we give an alternative proof based on the largest point probability
of the resulting multinomial count vector.
With $\nu$ from~\eqref{eq:positive}, define
\begin{equation}
 \textsf{C}_W:=\NX^{m/2}\left(\frac{3}{2\nu}\right)^{\NY/2},
 \qquad \textsf{c}_W:=\log_2\textsf{C}_W.
 \label{eq:multinomial-constant}
\end{equation}

\begin{lemma}\label{lem:count-entropy-lower}
Under~\eqref{eq:positive}, for every $n\ge1$ and $v\in\supp V$,
\begin{equation}
 H(\bm N\mid V=v)\ge\frac m2\log_2 n-\textsf{c}_W.
 \label{eq:conditional-count-floor}
\end{equation}
\end{lemma}
\noindent The proof is relegated to Appendix~\proofref{app:proof-count-entropy-lower}{count-entropy-lower}.

We now average over the two input words to obtain
\begin{equation}
 H(\bm N\mid V)
 \cmark{a}\sum_{v\in\supp V}\Pr\{V=v\}H(\bm N\mid V=v)
 \overset{\mathrm{(b)}}{\ge}\frac m2\log_2 n-\textsf{c}_W,
 \label{eq:averaged-count-floor}
\end{equation}
where (a) is the definition of conditional entropy, and (b) follows
from~\eqref{eq:conditional-count-floor}.
Let $\textsf{C}:=\textsf{C}_m+\textsf{c}_W$.
Subtracting~\eqref{eq:averaged-count-floor} from~\eqref{eq:covrank-entropy}
in~\eqref{eq:converse-entropy-split} cancels the contribution
$\tfrac m2\log_2 n$ from channel noise.

\begin{proposition}\label{thm:converse}
For any joint input distribution, any $n\ge1$, and any nonempty
$\mathcal S\subseteq\{1,2\}$, we have
\begin{equation}
 I(\bm X_{\mathcal S}^n;\bm N\mid\bm X_{\mathcal S^c}^n)
 \le\frac{d_{\mathcal S}}{2}\log_2 n+\textsf{C}.
 \label{eq:individual-info}
\end{equation}
For codes with independent encoders and vanishing average error,
$\limsup_{n\to\infty}\textsf{R}_{\mathcal S}^{(n)}\le d_{\mathcal S}/2$.
\end{proposition}
\noindent The proofs of the individual and sum-rate bounds are relegated to
Appendices~\proofref{app:converse-start-fano}{converse-rates}
and~\proofref{app:proof-capacity}{converse-sum}, respectively.

Combining~\eqref{eq:converse-count-definition} and~\eqref{eq:individual-info} gives
$(1-\pe)\textsf{R}_{\mathcal S}^{(n)}\le d_{\mathcal S}/2+(\textsf{C}+1)/\log_2 n$.
For $\mathcal S=\{1\},\{2\},\{1,2\}$, respectively, we obtain
\begin{equation}
 \begin{aligned}
 I(\bm X_1^n;\bm N\mid\bm X_2^n)
 &\le\tfrac{d_1}{2}\log_2 n+\textsf{C}
 &&\overset{\mathrm{(a)}}{\Longrightarrow}\quad \textsf{R}_1
  \le\frac{d_1}{2}\cmark{b}\frac{\dim(\bP\ker\bm S_1)}{2},\\
 I(\bm X_2^n;\bm N\mid\bm X_1^n)
 &\le\tfrac{d_2}{2}\log_2 n+\textsf{C}
 &&\overset{\mathrm{(a)}}{\Longrightarrow}\quad \textsf{R}_2
  \le\frac{d_2}{2}\cmark{b}\frac{\dim(\bP\ker\bm S_2)}{2},\\
 I(\bm X_1^n,\bm X_2^n;\bm N)
 &\le\tfrac{d}{2}\log_2 n+\textsf{C}
 &&\overset{\mathrm{(a)}}{\Longrightarrow}\quad \textsf{R}_1+\textsf{R}_2
  \le\frac{d}{2}\cmark{b}\frac{\rank\bP-1}{2},
 \end{aligned}
 \label{eq:converse-rate-specializations}
\end{equation}
where (a) follows by letting $n\to\infty$ with $\pe\to0$, and (b) uses
the dimensions in~\eqref{eq:channel-dimensions}.
These are the three constraints in~\eqref{eq:rate-region}.

\section{Conclusion}

We characterized the capacity region of a strictly positive
two-sender PMAC with independent encoders and arbitrary
channel matrix rank, provided that $d_1,d_2\ge1$.
The capacity regions under maximal and average error coincide.
The individual rate bound for sender~$i$ is $d_i/2$,
and the sum-rate bound is $(\rank\bP-1)/2$.

For achievability, each sender varies its symbol frequencies
to realize private and shared output directions. Mixed-radix coding
separates the senders' contributions on the shared directions.
For the converse, we derived matching rate bounds by
exploiting the covariance structure and entropy of
the output counts.

\appendices

\section{Achievability}
\label{app:achievability}

\subsection{Private and shared output directions}
\label{app:private-shared-proof}
\begin{proof}[Proof of Lemma~\ref{thm:geometry}]
\leavevmode\hypertarget{proof.private-shared}{}%
By~\eqref{eq:scaled-allocation}, sender~$i$'s contribution
to the target output mean is
\[
 \bP\bm w_i^\star(m_i)
 =\underbrace{\bP\bm b_i}_{\text{fixed component}}
 +\underbrace{\bP\bm Z_i\bm t_i(m_i)}
             _{\text{message-dependent component}}.
\]
Since $\bP\bm b_i$ is independent of $m_i$, it contributes
no information-bearing dimension.
By varying $\bm t_i(m_i)$, sender~$i$ changes the output mean
along the directions given by the columns of $\bP\bm Z_i$.
Thus
\begin{equation}
 \mathcal V_i=\col(\bP\bm Z_i)=\mathcal D_i\oplus\mathcal H,
 \qquad
 d_i\cmark{a}\dim(\bP\ker\bm S_i)
 \cmark{b}\rank(\bP\bm Z_i)
 \cmark{c}p_i+h,
 \label{eq:rank-restriction-derivation}
\end{equation}
where (a) uses~\eqref{eq:channel-dimensions},
(b) follows because the columns of $\bP\bm Z_i$ form a basis
of $\mathcal V_i$ by~\eqref{eq:ordered-basis}, and
(c) counts the private and shared directions
in~\eqref{eq:output-bases}.

We next show that the columns of $\bm G$ form a basis
of $\mathcal V$.
By~\eqref{eq:stacked-map}, they span $\mathcal V_1+\mathcal V_2$.
Any vector in $\mathcal D_1\cap\mathcal V_2$ belongs to
$\mathcal V_1\cap\mathcal V_2=\mathcal H$ and is also
orthogonal to $\mathcal H$.
Thus $\mathcal D_1\cap\mathcal V_2=\{\zero\}$.
Since $\mathcal V_2=\mathcal D_2\oplus\mathcal H$,
the columns of $\bm G$ are linearly independent.
Hence
\begin{equation}
 \mathcal V=\mathcal D_1\oplus\mathcal D_2\oplus\mathcal H,\qquad
 \rank\bm G\cmark{a}\dim\mathcal V
 \cmark{b}p_1+p_2+h
 \cmark{c}d_1+d_2-h,
 \label{eq:total-space}
\end{equation}
where (a) uses the basis just established,
(b) adds the dimensions of the three subspaces,
and (c) uses $d_i=p_i+h$.

It remains to show that $\dim\mathcal V=\rank\bP-1$.
The map $\bm S_i$ retains the marginal of sender~$\bar i$.
Thus changing only sender~$i$'s symbol leaves this marginal fixed.
For $(x_1,x_2)\in\calX$, let $\bm e_{x_1,x_2}\in\R^{\NX}$
denote the corresponding unit vector, so that
$\bq_{x_1,x_2}=\bP\bm e_{x_1,x_2}$.
Fix $(x_1^\circ,x_2^\circ)\in\calX$ and let
$\bq_0:=\bq_{x_1^\circ,x_2^\circ}$.

If $\bm S_i\bm u=\bm S_i\bm v$ for $\bm u,\bm v\in\R^{\NX}$,
then $\bm u-\bm v\in\ker\bm S_i$ and hence
$\bP\bm u-\bP\bm v\in\bP\ker\bm S_i=\mathcal V_i$.
For any $(x_1,x_2)\in\calX$, we change one sender's symbol at a time
by using the intermediate pair $(x_1^\circ,x_2)$. This gives
\begin{equation}
 \begin{aligned}
 \bq_{x_1,x_2}-\bq_0
 &=
 \underbrace{\bq_{x_1,x_2}-\bq_{x_1^\circ,x_2}}_{\in\mathcal V_1}
 +\underbrace{\bq_{x_1^\circ,x_2}
 -\bq_{x_1^\circ,x_2^\circ}}_{\in\mathcal V_2}\\
 &\in\mathcal V_1+\mathcal V_2=\mathcal V,
 \end{aligned}
 \label{eq:reference-shift}
\end{equation}
where the first difference keeps $x_2$ fixed and the second keeps
$x_1^\circ$ fixed. The last equality follows
from~\eqref{eq:capacity-dimensions}.

By~\eqref{eq:reference-shift}, every column of $\bP$ belongs to
$\bq_0+\mathcal V$, so $\col\bP\subseteq\spanop\{\bq_0\}+\mathcal V$.
The reverse inclusion holds because $\bq_0$ is a column of $\bP$
and $\mathcal V_i=\bP\ker\bm S_i\subseteq\col\bP$ for $i=1,2$.
Thus,
\[
 \col\bP=\spanop\{\bq_0\}+\mathcal V.
\]

We now show that $\bq_0$ contributes exactly one additional
dimension to $\mathcal V$.
For $i\in\{1,2\}$, we have
\[
 \one_{\NY}^\top\bP\bm Z_i
 \cmark{a}\one_{\NX}^\top\bm Z_i
 \cmark{b}\one_{\textsf{N}_{\mathcal X_{\bar{i}}}}^\top
 \bm S_i\bm Z_i
 \cmark{c}\zero^\top,
\]
where (a) follows because each column of $\bP$ is a PMF
by~\eqref{eq:channel-matrix},
(b) follows because each column of $\bm S_i$ sums to one
by~\eqref{eq:group-sum-kronecker}, and
(c) uses $\bm S_i\bm Z_i=\zero$
in~\eqref{eq:ordered-basis}.
By~\eqref{eq:rank-restriction-derivation}, the columns of $\bP\bm Z_i$
span $\mathcal V_i$, so every vector in $\mathcal V_1+\mathcal V_2$
sums to zero. Since $\bq_0$ sums to one, $\alpha\bq_0\in\mathcal V$
implies $0=\one_{\NY}^\top(\alpha\bq_0)=\alpha$.
Thus $\spanop\{\bq_0\}\cap\mathcal V=\{\zero\}$.
Consequently,
\begin{equation}
 \begin{aligned}
 \col\bP
 &\cmark{a}\spanop\{\bq_0\}+\mathcal V
 \cmark{b}\spanop\{\bq_0\}\oplus\mathcal V,\\
 \dim\mathcal V
 &\cmark{c}\rank\bP-1
 \cmark{d}d,
 \end{aligned}
 \label{eq:one-fixed-dimension}
\end{equation}
where (a) follows from the two inclusions above,
(b) uses $\spanop\{\bq_0\}\cap\mathcal V=\{\zero\}$,
(c) uses $\dim\spanop\{\bq_0\}=1$, and
(d) follows from~\eqref{eq:channel-dimensions}.
Combining~\eqref{eq:rank-restriction-derivation},
\eqref{eq:total-space}, and~\eqref{eq:one-fixed-dimension}
proves~\eqref{eq:total-direction-count}.
\end{proof}

\subsection{Minimum distance between target output PMFs}
\label{app:distance-proof}
\begin{proof}[Proof of Lemma~\ref{lem:ideal-distance}]
\leavevmode\hypertarget{proof.ideal-distance}{}%
On a private direction with $\textsf{J}^{\rm p}_{i,k}>0$,
\eqref{eq:private-label} gives a spacing of $\eta/\textsf{J}^{\rm p}_{i,k}$
between consecutive values of $\xi_{i,k}$.
On a shared direction $k$ with $\textsf{L}_k>0$, abbreviate
$\textsf{J}_i:=\textsf{J}^{\rm h}_{i,k}$ and let
$u:=j_{1,k}+\textsf{B}_{1,k}j_{2,k}$. By~\eqref{eq:radix},
\begin{equation}
 u+\textsf{L}_k
 =\underbrace{(j_{1,k}+\textsf{J}_1)}_{\in[0:\textsf{B}_{1,k}-1]}
 +\textsf{B}_{1,k}\underbrace{(j_{2,k}+\textsf{J}_2)}_{\in[0:\textsf{B}_{2,k}-1]} .
 \label{eq:shared-separation-proof}
\end{equation}
Division of $u+\textsf{L}_k$ by $\textsf{B}_{1,k}$ recovers the first shifted label
as the remainder and the second as the quotient. Conversely,
every integer from $0$ to $\textsf{B}_{1,k}\textsf{B}_{2,k}-1=2\textsf{L}_k$ has such a
representation. Thus the two labels map bijectively to $[-\textsf{L}_k:\textsf{L}_k]$.
By~\eqref{eq:mixed-radix-map}, the sum of the two coefficients is
$\eta u/\textsf{L}_k$, so consecutive sums differ by $\eta/\textsf{L}_k$.
This also holds if one sender~$i$ has only the label $0$, in which
case $\textsf{B}_{i,k}=1$. If $\textsf{L}_k=0$, both coefficients are zero.

By~\eqref{eq:message-tuples}, every combination of labels is allowed.
Distinct message pairs differ in at least one coordinate of $\bm v$.
The smallest spacing among the coordinates that can vary is $\eta/\Gamma_n$.
Choose two message pairs whose coefficient vectors differ
by $\eta/\Gamma_n$ in one coordinate and agree elsewhere.
Hence
\begin{equation}
 \min_{\bm m\ne\bm m'}\|\bm v(\bm m')-\bm v(\bm m)\|_\infty
 =\frac{\eta}{\Gamma_n}.
 \label{eq:merged-level-gap}
\end{equation}

For any $\bm x\in\R^d$,
\begin{equation}
 \|\bm G\bm x\|_\infty
 \overset{\mathrm{(a)}}{\ge}\frac{\|\bm G\bm x\|_2}{\sqrt{\NY}}
 \overset{\mathrm{(b)}}{\ge}\frac{\sigma_{\min}(\bm G)}{\sqrt{\NY}}\|\bm x\|_2
 \overset{\mathrm{(c)}}{\ge}\kappa\|\bm x\|_\infty,
 \label{eq:ideal-output-separation}
\end{equation}
where (a) uses $\|\bm y\|_2\le\sqrt{\NY}\,\|\bm y\|_\infty$ for $\bm y\in\R^{\NY}$,
(b) follows from the definition of the smallest singular value,
and (c) uses $\|\bm x\|_2\ge\|\bm x\|_\infty$ and
$\kappa=\sigma_{\min}(\bm G)/\sqrt{\NY}$.
By Lemma~\ref{lem:private-shared}, $\bm G$ has full column rank,
so $\kappa>0$.
Taking $\bm x=\bm v(\bm m')-\bm v(\bm m)$
in~\eqref{eq:ideal-output-separation}, applying~\eqref{eq:target-mean-map},
and minimizing over distinct message pairs gives the first
inequality in~\eqref{eq:distance-lemma}.
The equality follows from~\eqref{eq:merged-level-gap}.
\end{proof}

\subsection{Effect of rounding on the output means and minimum distance}
\label{app:rounding-proof}
\begin{proof}[Proof of Lemma~\ref{lem:rounding}]
\leavevmode\hypertarget{proof.local-counts}{}%
For the rounding procedure in~\eqref{eq:all-active-schedule}
and~\eqref{eq:scheduled-packing}, let $f_j:=x_j-\lfloor x_j\rfloor$
denote the fractional part of $x_j$.
The number of entries increased by one satisfies
\[
 \textsf{N}-\sum_j\lfloor x_j\rfloor
 \in\left\{\left\lfloor\sum_j f_j\right\rfloor,
            \left\lceil\sum_j f_j\right\rceil\right\}
 \subseteq[0:|\{j:f_j>0\}|].
\]
Only entries with a positive fractional part can receive an increment.
Thus
\begin{equation}
 [\mathcal R_{\textsf{N}}(\bm x)]_j
 \in\{\lfloor x_j\rfloor,\lceil x_j\rceil\},\qquad
 \one^\top\mathcal R_{\textsf{N}}(\bm x)=\textsf{N},\qquad
 \|\mathcal R_{\textsf{N}}(\bm x)-\bm x\|_\infty<1.
 \label{eq:largest-remainder}
\end{equation}
Applying~\eqref{eq:largest-remainder} to~\eqref{eq:all-active-schedule}
gives $|n_{i,x_{\bar{i}}}-n\textsf{T}_{i,x_{\bar{i}}}|<1$.
Since $\textsf{T}_{i,x_{\bar{i}}}>0$ is fixed, every interval has positive
length for all sufficiently large $n$.
By~\eqref{eq:constraint-intervals}, the target counts in
$\textsf{I}_{i,x_{\bar{i}}}$ sum to $n\textsf{T}_{i,x_{\bar{i}}}$ for every $m_i$.
Applying~\eqref{eq:largest-remainder} to~\eqref{eq:scheduled-packing}
and using~\eqref{eq:local-fractions} gives
\begin{equation}
 \bm k_i(m_i)\in\Z_{\ge0}^{\NX},\qquad
 \bm S_i\bm k_i(m_i)=\bm n_i,\qquad
 \|\bm w_i^{(n)}(m_i)-\bm w_i^\star(m_i)\|_\infty<\frac1n .
 \label{eq:allocation-accuracy}
\end{equation}

For each $\bm m$, let $\bm u:=\bm\rho_{\bm m}-\bm\rho^\star(\bm m)$.
By~\eqref{eq:allocation-accuracy}, the error in the joint input type satisfies
\[
 \|\bm u\|_1
 \lmark{a}\sum_{i=1}^2\|\bm w_i^{(n)}(m_i)-\bm w_i^\star(m_i)\|_1
 \lmark{b}\NX\sum_{i=1}^2\|\bm w_i^{(n)}(m_i)-\bm w_i^\star(m_i)\|_\infty
 \overset{\mathrm{(c)}}{<}\frac{2\NX}{n},
\]
where (a) applies the triangle inequality to~\eqref{eq:actual-sum}
and~\eqref{eq:ideal-table}, (b) bounds each of the $\NX$ absolute
values by their maximum, and (c) uses~\eqref{eq:allocation-accuracy}.
Since both input PMFs have unit mass, $\one^\top\bm u=0$.
For every $y\in\calY$,
\begin{equation}
 |[\bc_n(\bm m)-\bc^\star(\bm m)]_y|
 \cmark{a}\left|\sum_{(x_1,x_2)\in\calX}\bigl(W(y\mid x_1,x_2)-\tfrac12\bigr)u_{(x_1,x_2)}\right|
 \lmark{b}\tfrac12\|\bm u\|_1
 \lmark{c}\frac{\NX}{n},
 \label{eq:mean-accuracy}
\end{equation}
where (a) uses~\eqref{eq:actual-mean}, \eqref{eq:ideal-table},
and $\one^\top\bm u=0$, (b) uses
$|W(y\mid x_1,x_2)-1/2|\le1/2$, and (c) uses the preceding
bound on $\|\bm u\|_1$.
Maximizing~\eqref{eq:mean-accuracy} over $y$ and $\bm m$
proves the first inequality in~\eqref{eq:rounding-transfer}.

For $\bm m\ne\bm m'$,
\[
 \left|\|\bc_n(\bm m)-\bc_n(\bm m')\|_\infty
       -\|\bc^\star(\bm m)-\bc^\star(\bm m')\|_\infty\right|
 \lmark{a}2\max_{\bm m''}\|\bc_n(\bm m'')-\bc^\star(\bm m'')\|_\infty
 \lmark{b}\frac{2\NX}{n},
\]
where (a) uses the reverse triangle inequality, and (b) uses~\eqref{eq:mean-accuracy}.
Since this bound holds for every pair, the two minima in
\eqref{eq:implemented-mean-distance} and~\eqref{eq:target-mean-distance}
differ by at most $2\NX/n$.
\end{proof}

\subsection{Maximal error of nearest-mean decoding}
\label{sec:full-observation-bounds}
\begin{proof}[Proof of Lemma~\ref{lem:concentration-decoding}]
\leavevmode\hypertarget{proof.concentration-decoding}{}%
Fix a message pair $\bm m$ and let
$\widehat{\bm p}:=\bm P_{\bm Y^n}$.
For $t\in[1:n]$ and $y\in\calY$, define
$p_{t,y}:=\Pr\{\widetilde Y_t=y\mid\bm M=\bm m\}$.
By~\eqref{eq:empirical-vector},
$\widehat p_y=n^{-1}\sum_{t=1}^n
\mathds{1}\{\widetilde Y_t=y\}$.
Thus
\begin{equation}
 \Var(\widehat p_y\mid\bm M=\bm m)
 \cmark{a}\frac{1}{n^2}\sum_{t=1}^n p_{t,y}(1-p_{t,y})
 \lmark{b}\frac{1}{4n},
 \label{eq:bernoulli-sum-variance}
\end{equation}
where (a) uses the conditional independence of the channel
outputs in~\eqref{eq:dmc-product}, and (b) uses
$p_{t,y}(1-p_{t,y})\le1/4$.
For $\delta>0$, we have
\begin{equation}
 \begin{aligned}
 \Pr\left\{
 \|\widehat{\bm p}-\bc_n(\bm m)\|_\infty\ge\delta
 \,\middle|\,\bm M=\bm m\right\}& \lmark{a}
 \sum_{y\in\calY}
 \Pr\left\{
 |\widehat p_y-c_{n,y}(\bm m)|\ge\delta
 \,\middle|\,\bm M=\bm m\right\}\\
 &\quad\lmark{b}
 \frac{\sum_{y\in\calY}
 \Var(\widehat p_y\mid\bm M=\bm m)}{\delta^2}
 \lmark{c}\frac{\NY}{4n\delta^2},
 \end{aligned}
 \label{eq:vector-concentration}
\end{equation}
where (a) uses the union bound,
(b) applies Chebyshev's inequality with
$\mathbb E_{\bm Y^n\mid\bm M=\bm m}[\widehat{\bm p}]
=\bc_n(\bm m)$ by~\eqref{eq:actual-mean}, and
(c) uses~\eqref{eq:bernoulli-sum-variance}.
Since probabilities are at most one, this proves~\eqref{eq:concentration-statement}.
Let $\widehat{\bm m}$ be the pair selected by~\eqref{eq:nearest-mean-decoder}.
If $\widehat{\bm m}\ne\bm m$, then
\begin{equation}
 \begin{aligned}
 \textsf{D}_n
 &\lmark{a}
 \|\bc_n(\widehat{\bm m})-\bc_n(\bm m)\|_\infty\lmark{b}
 \|\bc_n(\widehat{\bm m})-\widehat{\bm p}\|_\infty
 +\|\widehat{\bm p}-\bc_n(\bm m)\|_\infty\lmark{c}
 2\|\widehat{\bm p}-\bc_n(\bm m)\|_\infty,
 \end{aligned}
 \label{eq:half-distance-proof}
\end{equation}
where (a) uses the definition of the minimum distance,
(b) uses the triangle inequality, and
(c) follows from the decoding rule
in~\eqref{eq:nearest-mean-decoder}.
For $\textsf{D}_n>0$, we obtain
\begin{equation}
 \begin{aligned}
 \pe
 &\lmark{a}\textsf{P}_{e,\max}^{(n)}\lmark{b}\max_{\bm m}
 \Pr\left\{
 \|\widehat{\bm p}-\bc_n(\bm m)\|_\infty
 \ge\frac{\textsf{D}_n}{2}
 \,\middle|\,\bm M=\bm m\right\}\lmark{c}
 \min\!\left\{1,\frac{\NY}{n\textsf{D}_n^2}\right\},
 \end{aligned}
 \label{eq:error-bound-before-ranges}
\end{equation}
where (a) bounds the average error probability by the
maximal error probability,
(b) follows from~\eqref{eq:half-distance-proof}, and
(c) uses~\eqref{eq:concentration-statement}
with $\delta=\textsf{D}_n/2$.
\end{proof}

\subsection{Achievable rates and maximal error}
\label{app:rate-proof}
\begin{proof}[Proof of Proposition~\ref{prop:achievable-growth}]
\leavevmode\hypertarget{proof.achievable-growth}{}%
Fix an interior point $(\textsf{R}_1,\textsf{R}_2)$
of $\mathcal R$.
We first determine how the exponents $a_i$ and $\beta_i$
affect the minimum distance and achievable rates.
We then choose these exponents to achieve the target
rate pair with vanishing maximal error probability.

Fix $a_i,\beta_i\ge0$ independently of $n$, with
$a_i=0$ if $p_i=0$ and $\beta_i=0$ if $h=0$.
Since $x/2\le\lfloor x\rfloor\le x$ for $x\ge1$,
by~\eqref{eq:grid-function}, each private direction satisfies
$n^{a_i}/2\le\textsf{J}_{a_i}(n)\le n^{a_i}$.

For $h>0$, abbreviate $\textsf{J}_i:=\textsf{J}_{\beta_i}(n)$.
By~\eqref{eq:gamma-grid},
$\textsf{L}_k=\textsf{J}_1+\textsf{J}_2+2\textsf{J}_1\textsf{J}_2$.
Hence
\begin{equation}
 \tfrac12 n^{\beta_1+\beta_2}
 \lmark{a}2\textsf{J}_1\textsf{J}_2
 \lmark{b}\textsf{L}_k
 \lmark{c}4\textsf{J}_1\textsf{J}_2
 \lmark{d}4n^{\beta_1+\beta_2},
 \label{eq:grid-product-bound}
\end{equation}
where (a) uses $\textsf{J}_i\ge n^{\beta_i}/2$,
(b) uses $\textsf{J}_i\ge0$,
(c) uses $\textsf{J}_1+\textsf{J}_2\le2\textsf{J}_1\textsf{J}_2$ since $\textsf{J}_i\ge1$,
and (d) uses $\textsf{J}_i\le n^{\beta_i}$.
Since $\Gamma_n$ is the largest denominator among
the private and shared directions
in~\eqref{eq:uniform-spacing}, its growth is determined
by the largest exponent among $a_1$, $a_2$, and
$\beta_1+\beta_2$.
Thus,
\begin{equation}
 \Gamma_n=o(\sqrt n)
 \quad\Longleftrightarrow\quad
 \max\{a_1,a_2,\beta_1+\beta_2\}<\frac12.
 \label{eq:reliable-exponents}
\end{equation}

For $\alpha\ge0$, by~\eqref{eq:grid-function},
the number of labels on a direction with exponent
$\alpha$ satisfies
$
 n^\alpha
 \lmark{a}2\textsf{J}_\alpha(n)+1
 \lmark{b}2n^\alpha+1
 \lmark{c}3n^\alpha,
$
where (a) uses $\lfloor n^\alpha\rfloor\ge n^\alpha/2$,
(b) uses $\lfloor n^\alpha\rfloor\le n^\alpha$, and
(c) uses $n^\alpha\ge1$.
Taking logarithms and dividing by $\log_2 n$ gives
\begin{equation}
 \alpha
 \lmark{a}
 \frac{\log_2(2\textsf{J}_\alpha(n)+1)}{\log_2 n}
 \lmark{b}
 \alpha+\frac{\log_2 3}{\log_2 n}
 \longrightarrow\alpha,
 \label{eq:grid-rate}
\end{equation}
where (a) and (b) use the lower and upper bounds
on the number of labels, respectively.
Consequently,
\begin{equation}
 \begin{aligned}
 \lim_{n\to\infty}\textsf{R}_i^{(n)}
 &\cmark{a}\lim_{n\to\infty}
 \frac{p_i\log_2(2\textsf{J}_{a_i}(n)+1)
 +h\log_2(2\textsf{J}_{\beta_i}(n)+1)}
 {\log_2 n}\cmark{b}p_i a_i+h\beta_i,
 \end{aligned}
 \label{eq:achieved-rate-sums}
\end{equation}
where (a) substitutes the number of messages
in~\eqref{eq:message-sizes}
using~\eqref{eq:boundary-ranges},
and (b) follows from~\eqref{eq:grid-rate}.
By~\eqref{eq:reliable-exponents}
and~\eqref{eq:achieved-rate-sums}, it suffices to choose
$a_i,\beta_i\ge0$ satisfying
$ p_i a_i+h\beta_i=\textsf{R}_i,\quad i=1,2,
 \,
 \max\{a_1,a_2,\beta_1+\beta_2\}<\frac12.$
Since $(\textsf{R}_1,\textsf{R}_2)$ lies in the interior
of $\mathcal R$, all three upper bounds
in~\eqref{eq:rate-region} hold strictly.
Thus,
\begin{equation}
 \theta:=\max\!\left\{
 \frac{\textsf{R}_1}{d_1},
 \frac{\textsf{R}_2}{d_2},
 \frac{\textsf{R}_1+\textsf{R}_2}{d}
 \right\}<\frac12.
 \label{eq:rate-region-from-grids}
\end{equation}

Allocate each sender's rate to its private directions
first and the remaining rate to the shared directions.
Specifically, with $(x)^+:=\max\{x,0\}$, choose
$a_i,\beta_i\ge0$ satisfying
\begin{equation}
 p_i a_i=\min\{\textsf{R}_i,p_i\theta\},
 \qquad
 h\beta_i=(\textsf{R}_i-p_i\theta)^+,
 \label{eq:target-grid-exponents}
\end{equation}
with $a_i=0$ if $p_i=0$ and $\beta_i=0$ if $h=0$.
When $h=0$, we have $d_i=p_i$ and
$\textsf{R}_i\le p_i\theta$, so no rate remains
for the shared directions.
For the private directions,~\eqref{eq:target-grid-exponents}
immediately gives $a_i\le\theta$.
For the shared directions, we have
\begin{equation}
 \begin{aligned}
 h(\beta_1+\beta_2)
 &\cmark{a}
 (\textsf{R}_1-p_1\theta)^+
 +(\textsf{R}_2-p_2\theta)^+\\
 &\cmark{b}\max\bigl\{0,\,
 \textsf{R}_1-p_1\theta,\,
 \textsf{R}_2-p_2\theta,\,
 \textsf{R}_1+\textsf{R}_2-(p_1+p_2)\theta\bigr\}\\
 &\lmark{c}h\theta,
 \end{aligned}
 \label{eq:shared-exponent-bound}
\end{equation}
where (a) uses~\eqref{eq:target-grid-exponents},
(b) uses $(x)^++(y)^+=\max\{0,x,y,x+y\}$, and
(c) uses $\textsf{R}_i\le(p_i+h)\theta$ and
$\textsf{R}_1+\textsf{R}_2\le(p_1+p_2+h)\theta$
by~\eqref{eq:total-direction-count}
and~\eqref{eq:rate-region-from-grids}.
For $h>0$, dividing~\eqref{eq:shared-exponent-bound}
by $h$ gives $\beta_1+\beta_2\le\theta$.
The same inequality holds for $h=0$ since
$\beta_1=\beta_2=0$.
Combining these bounds with~\eqref{eq:rate-region-from-grids} gives
$\max\{a_1,a_2,\beta_1+\beta_2\}\le\theta<1/2$.
Hence,~\eqref{eq:reliable-exponents} yields
$\Gamma_n=o(\sqrt n)$.

Moreover, for $i=1,2$, we have
\[
 \begin{aligned}
 \lim_{n\to\infty}\textsf{R}_i^{(n)}
 &\cmark{a}p_i a_i+h\beta_i\cmark{b}\min\{\textsf{R}_i,p_i\theta\}
 +(\textsf{R}_i-p_i\theta)^+\cmark{c}\textsf{R}_i,
 \end{aligned}
\]
where (a) follows from~\eqref{eq:achieved-rate-sums},
(b) substitutes~\eqref{eq:target-grid-exponents}, and
(c) uses $\min\{x,y\}+(x-y)^+=x$.
Since $\Gamma_n=o(\sqrt n)$, we have
\[
 \sqrt n\,\textsf{D}_n
 \overset{\mathrm{(a)}}{\ge}
 \sqrt n\,\textsf{D}_n^\star-\frac{2\NX}{\sqrt n}
 \overset{\mathrm{(b)}}{\ge}
 \frac{\kappa\eta\sqrt n}{\Gamma_n}
 -\frac{2\NX}{\sqrt n}
 \longrightarrow\infty,
\]
where (a) follows from~\eqref{eq:rounding-transfer},
and (b) follows from~\eqref{eq:distance-lemma}.
Hence, by~\eqref{eq:error-statement},
$\textsf{P}_{e,\max}^{(n)}
\le\NY/(n\textsf{D}_n^2)\to0$.
This proves~\eqref{eq:ideal-limits}.
\end{proof}

\noindent\hypertarget{proof.finish-achievability}{}%
By~\eqref{eq:rate-region}, $\mathcal R$ is closed
and convex with nonempty interior since $d_1,d_2,d\ge1$.
Thus, every boundary point is a limit of interior points.
Proposition~\ref{prop:achievable-growth} and the closedness
of $\mathcal C_{\max}$ therefore imply
$\mathcal R\subseteq\mathcal C_{\max}$.

\section{Converse}
\label{app:converse-full}\label{sec:converse-full}

Fix a sequence of codes satisfying~\eqref{eq:independent-encoder-laws}
with average joint error $\pe\to0$.

\subsection{Information bound and individual rates}
\label{app:converse-start-fano}
\begin{proof}[Proof of the information and individual rate bounds in Proposition~\ref{thm:converse}]
\leavevmode\hypertarget{proof.converse-rates}{}\par
For fixed $n\ge2$, we reveal $\bm X_2^n$ to the receiver and write
sender~1's rate as
\[
 \textsf{R}_1^{(n)}
 =\frac{\log_2\textsf{M}_1}{\log_2n}
 \cmark{a}\frac{H(M_1)}{\log_2n}
 \cmark{b}\frac{H(M_1\mid\bm X_2^n)}{\log_2n},
\]
where (a) uses the uniform distribution of $M_1$, and (b) uses
$M_1\perp\bm X_2^n$ by~\eqref{eq:independent-encoder-laws}.
Applying Fano's inequality~\cite{CoverThomas2006} to the original decoder's estimate
$\widehat M_1$ of $M_1$ gives
\begin{align}
    H(M_1\mid\bm Y^n,\bm X_2^n)
 \lmark{a}H(M_1\mid\bm Y^n)
 \lmark{b}H(M_1\mid\widehat M_1)
 \lmark{c}1+\pe\log_2 \textsf{M}_1,\label{EQ_cond_H_M1}   
\end{align}
 where (a) holds because conditioning reduces entropy,
(b) follows by data processing for $M_1\to\bm Y^n\to\widehat M_1$,
and (c) follows from Fano's inequality with
$\Pr\{\widehat M_1\ne M_1\}\le\pe$.

With $m=\NY-1$ and $\bm N=(N_y)_{y=1}^m$ as in
Section~\ref{sec:converse-result}, we combine the rate identity
and the conditional entropy bound to obtain
\begin{align}
 \textsf{R}_1^{(n)}
 &\cmark{a}
 \frac{H(M_1\mid\bm Y^n,\bm X_2^n)+I(M_1;\bm Y^n\mid\bm X_2^n)}
      {\log_2 n}\notag\\*
 &\lmark{b}\pe \textsf{R}_1^{(n)}
       +\frac{1+I(M_1;\bm Y^n\mid\bm X_2^n)}{\log_2 n}
 \lmark{c}\pe \textsf{R}_1^{(n)}
       +\frac{1+I(\bm X_1^n;\bm Y^n\mid\bm X_2^n)}{\log_2 n}\notag\displaybreak[1]\\
 &\cmark{d}\pe \textsf{R}_1^{(n)}
       +\frac{1+I(\bm X_1^n;\bm P_{\bm Y^n}\mid\bm X_2^n)}{\log_2 n}
 \cmark{e}\pe \textsf{R}_1^{(n)}
       +\frac{1+I(\bm X_1^n;\bm N\mid\bm X_2^n)}{\log_2 n},
 \label{eq:fano-count-target}
\end{align}
where (a) uses the chain rule for $H(M_1\mid\bm X_2^n)$,
(b) uses \eqref{EQ_cond_H_M1} and $\log_2\textsf{M}_1=\textsf{R}_1^{(n)}\log_2n$,
(c) follows by data processing for $M_1\to\bm X_1^n\to\bm Y^n$
given $\bm X_2^n$, (d) applies Lemma~\ref{lem:type-sufficiency} with $A=\bm X_1^n$ and $B=\bm X_2^n$,
and (e) uses the one-to-one correspondence between $\bm N$
and $\bm P_{\bm Y^n}$ given by $N_{\NY}=n-\sum_{y=1}^m N_y$
and $N_y=n[\bm P_{\bm Y^n}]_y$ for $y\in\calY$.
\par

\phantomsection\label{app:proof-converse}\hypertarget{proof.converse-information}{}%
Recall $V=(\bm X_1^n,\bm X_2^n)$ from~\eqref{eq:converse-side-information}.
For any joint input distribution, $n\ge1$, and $i\in\{1,2\}$,
\begin{align}
 I(\bm X_i^n;\bm N\mid\bm X_{\bar{i}}^n)
 &=H(\bm N\mid\bm X_{\bar{i}}^n)-H(\bm N\mid V)
 \lmark{a}\frac{m+d_i}{2}\log_2 n+\textsf{C}_m
       -H(\bm N\mid V)\notag\displaybreak[1]\\
 &\lmark{b}\frac{m+d_i}{2}\log_2 n+\textsf{C}_m
       -\left(\frac m2\log_2 n-\textsf{c}_W\right)
 \cmark{c}\frac{d_i}{2}\log_2 n+\textsf{C},
 \label{eq:individual-info-derived}
\end{align}
where (a) applies Lemma~\ref{lem:covrank} with $\mathcal S=\{i\}$,
$G=\bm X_{\bar{i}}^n$, and $d_{\mathcal S}=d_i$,
(b) uses~\eqref{eq:averaged-count-floor}, and (c) uses
$\textsf{C}=\textsf{C}_m+\textsf{c}_W$.

Substituting~\eqref{eq:individual-info-derived} into~\eqref{eq:fano-count-target}
for either sender gives, for any achievable pair,
\begin{equation}
 \textsf{R}_i\lmark{a}\liminf_{n\to\infty}\textsf{R}_i^{(n)}
 \le\limsup_{n\to\infty}\textsf{R}_i^{(n)}\lmark{b}\frac{d_i}{2},
 \qquad i\in\{1,2\},
 \label{eq:individual-rate-conclusion}
\end{equation}
where (a) follows from the definition of achievability in Section~\ref{sec:achievable-rates},
and (b) uses $\pe\to0$ and $1/\log_2 n\to0$.
\end{proof}

\subsection{Sum rate}
\label{app:proof-capacity}
\begin{proof}[Proof of the sum-rate bound in Proposition~\ref{thm:converse}]
\leavevmode\hypertarget{proof.converse-sum}{}\par
With cooperation, the sum-rate bound follows from Tang and
Polyanskiy~\cite[Thm.~1]{TangPolyanskiy2023}. We use
Lemmas~\ref{lem:covrank} and~\ref{lem:count-entropy-lower} to
derive the finite-blocklength information bound.
Let $\mathcal S=\{1,2\}$ and $\textsf{R}_\Sigma^{(n)}:=\textsf{R}_1^{(n)}+\textsf{R}_2^{(n)}$.
For $n\ge2$,
\begin{align}
 \textsf{R}_\Sigma^{(n)}
 &=\frac{\log_2(\textsf{M}_1\textsf{M}_2)}{\log_2 n}
 \cmark{a}\frac{H(\bm M)}{\log_2 n}
 \cmark{b}\frac{H(\bm M\mid\bm Y^n)+I(\bm M;\bm Y^n)}{\log_2 n}\notag\displaybreak[1]\\
 &\lmark{c}\pe \textsf{R}_\Sigma^{(n)}+\frac{1+I(\bm M;\bm Y^n)}{\log_2 n}
 \lmark{d}\pe \textsf{R}_\Sigma^{(n)}
       +\frac{1+I(\bm X_1^n,\bm X_2^n;\bm N)}{\log_2 n},
 \label{eq:joint-fano}
\end{align}
where (a) uses the independence and uniformity of the messages,
(b) uses the chain rule, (c) applies Fano's inequality to the message
pair, and (d) follows from data processing and Lemma~\ref{lem:type-sufficiency}
with constant side information.

To bound the information term in~\eqref{eq:joint-fano}, recall
from~\eqref{eq:converse-side-information} that, for
$\mathcal S=\{1,2\}$, $G=\bm X_{\mathcal S^c}^n$ is constant
and $X=\bm X_{\mathcal S}^n=(\bm X_1^n,\bm X_2^n)$. For any joint input distribution and $n\ge1$,
\begin{align}
 I(\bm X_1^n,\bm X_2^n;\bm N)
 &=H(\bm N)-H(\bm N\mid\bm X_1^n,\bm X_2^n)
 \lmark{a}\frac{m+d}{2}\log_2 n+\textsf{C}_m
       -H(\bm N\mid\bm X_1^n,\bm X_2^n)\notag\displaybreak[1]\\
 &\lmark{b}\frac{m+d}{2}\log_2 n+\textsf{C}_m
       -\left(\frac m2\log_2 n-\textsf{c}_W\right)
 \cmark{c}\frac d2\log_2 n+\textsf{C},
 \label{eq:joint-info-derived}
\end{align}
where (a) applies Lemma~\ref{lem:covrank} with $\mathcal S=\{1,2\}$,
$H(\bm N\mid G)=H(\bm N)$, and $d_{\mathcal S}=d$,
(b) uses~\eqref{eq:averaged-count-floor}, and (c) uses
$\textsf{C}=\textsf{C}_m+\textsf{c}_W$.

For $n\ge2$, we then have
\begin{equation}
 (1-\pe)\textsf{R}_\Sigma^{(n)}
 \lmark{a}\frac{1+I(\bm X_1^n,\bm X_2^n;\bm N)}{\log_2 n}
 \lmark{b}\frac{1+(d/2)\log_2 n+\textsf{C}}{\log_2 n}
 =\frac d2+\frac{\textsf{C}+1}{\log_2 n},
 \label{eq:fano-sum}
\end{equation}
where (a) follows by rearranging~\eqref{eq:joint-fano}, and
(b) follows from~\eqref{eq:joint-info-derived}.

Every achievable rate pair then satisfies
\begin{equation}
 \textsf{R}_1+\textsf{R}_2
 \lmark{a}\liminf_{n\to\infty}\textsf{R}_1^{(n)}
           +\liminf_{n\to\infty}\textsf{R}_2^{(n)}
 \lmark{b}\liminf_{n\to\infty}\textsf{R}_\Sigma^{(n)}
 \le\limsup_{n\to\infty}\textsf{R}_\Sigma^{(n)}
  \lmark{c}\frac d2,
 \label{eq:sum-rate-conclusion}
\end{equation}
where (a) uses the definition of achievability in Section~\ref{sec:achievable-rates},
(b) uses superadditivity of the lower limit, and (c) follows by dividing
\eqref{eq:fano-sum} by $1-\pe$ for large $n$ and taking the upper limit.

The three bounds in~\eqref{eq:individual-rate-conclusion}
and~\eqref{eq:sum-rate-conclusion} hold for every sequence with
vanishing average error. Since these inequalities define a closed set,
they hold throughout $\mathcal C_{\rm avg}$.
\end{proof}

\begin{proof}[Completion of the proof of Theorem~\ref{cor:capacity}]
\leavevmode\hypertarget{proof.capacity}{}%
Combining achievability and the converse gives
\begin{equation}
 \mathcal R
 \overset{\mathrm{(a)}}{\subseteq}\mathcal C_{\max}
 \overset{\mathrm{(b)}}{\subseteq}\mathcal C_{\rm avg}
 \overset{\mathrm{(c)}}{\subseteq}\mathcal R,
 \label{eq:both-errors}
\end{equation}
where (a) follows from Proposition~\ref{prop:achievable-growth} and
the closure argument in Appendix~\proofref{app:rate-proof}{finish-achievability},
(b) holds because every code satisfies $\pe\le\textsf{P}_{e,\max}^{(n)}$,
and (c) follows from Proposition~\ref{thm:converse}.
This proves~\eqref{eq:capacity}.
\end{proof}

\section{Supplemental Results}
\label{app:supplemental-results}
We prove Lemma~\ref{lem:type-sufficiency} on output-type sufficiency
and Lemmas~\ref{lem:covrank} and~\ref{lem:count-entropy-lower} on the entropy of
the output counts. Appendix~\ref{app:dither-proof} proves the conditional dithering identity.

\subsection{Information in the output type}
\label{app:observation}\label{app:proof-observation}

\begin{proof}[Proof of Lemma~\ref{lem:type-sufficiency}]
\leavevmode\hypertarget{proof.type-sufficiency}{}%
Let $T:=\bm P_{\bm Y^n}$.
Since permutation preserves the number of occurrences of each
symbol, we have $T=\bm P_{\widetilde{\bm Y}^n}$.
Thus, $T$ is a deterministic function of both
$\widetilde{\bm Y}^n$ and $\bm Y^n$.

Let $\mathfrak S_n$ denote the set of all $n!$ permutations
of $[1:n]$.
Fix a pre-permutation output word $\widetilde{\bm y}^n$
of type $t$ and any $\bm y^n\in\mathcal T^n(t)$.
Define the set of permutations mapping
$\widetilde{\bm y}^n$ to $\bm y^n$ by
\[
 \mathcal A(\widetilde{\bm y}^n,\bm y^n)
 :=\{\pi\in\mathfrak S_n:
       \pi(\widetilde{\bm y}^n)=\bm y^n\}.
\]
Since $\Pi$ is uniformly distributed over $\mathfrak S_n$,
we obtain
\begin{equation}
\begin{aligned}
 \Pr\{\bm Y^n=\bm y^n
       \mid A,B,\widetilde{\bm Y}^n=\widetilde{\bm y}^n\}&\cmark{a}
 \Pr\{\Pi(\widetilde{\bm y}^n)=\bm y^n
       \mid A,B,\widetilde{\bm Y}^n=\widetilde{\bm y}^n\}\\
 &\cmark{b}
 \Pr\{\Pi(\widetilde{\bm y}^n)=\bm y^n\}\\
 &=\sum_{\pi\in\mathcal A(\widetilde{\bm y}^n,\bm y^n)}
       \Pr\{\Pi=\pi\}\\
 &\cmark{c}
 \frac{|\mathcal A(\widetilde{\bm y}^n,\bm y^n)|}{n!}
 \cmark{d}
 \frac{\prod_{j\in\calY}(nt(j))!}{n!}
 \cmark{e}
 \frac{1}{|\mathcal T^n(t)|},
\end{aligned}
\label{eq:type-uniform}
\end{equation}
where (a) follows from
$\bm Y^n=\Pi(\widetilde{\bm Y}^n)$,
(b) uses the independence of $\Pi$ from
$(A,B,\widetilde{\bm Y}^n)$,
(c) uses $\Pr\{\Pi=\pi\}=1/n!$ for every
$\pi\in\mathfrak S_n$,
(d) holds because permuting the $nt(j)$ identical
occurrences of each symbol $j$ leaves the output word
unchanged, resulting in $\prod_{j\in\calY}(nt(j))!$
permutations per distinct output word, and
(e) follows from the type-class cardinality.

Words outside $\mathcal T^n(t)$ have probability zero.
By~\eqref{eq:type-uniform}, the conditional distribution of $\bm Y^n$
given $(A,B,\widetilde{\bm Y}^n)$ is uniform on $\mathcal T^n(T)$
and depends on the conditioning variables only through $T$.
Thus $(A,B,\widetilde{\bm Y}^n)\to T\to\bm Y^n$ is a Markov chain,
so $I(A;\bm Y^n\mid T,B)=0$.

Applying the chain rule to include the output type gives
\begin{equation}
\begin{aligned}
 I(A;\bm Y^n\mid B)
 &\cmark{a} I(A;T,\bm Y^n\mid B)\cmark{b} I(A;T\mid B)
             +I(A;\bm Y^n\mid T,B)\cmark{c} I(A;T\mid B),
\end{aligned}
\label{eq:type-sufficiency-chain}
\end{equation}
where (a) holds because $T$ is a deterministic function
of $\bm Y^n$, (b) follows from the chain rule, and
(c) follows from $I(A;\bm Y^n\mid T,B)=0$ derived above, which completes the proof.
\end{proof}

\subsection{Entropy bounds for output counts}
\label{app:converse-lemma-proofs}\label{app:proof-covrank}
\label{app:proof-count-entropy-lower}
\begin{proof}[Proof of Lemma~\ref{lem:covrank}]
\leavevmode\hypertarget{proof.covrank}{}%
To bound $H(\bm N\mid G)$, fix any joint input distribution and
$g\in\supp G$. In expectation and covariance subscripts, $g$ and $x$
denote conditioning on $G=g$ and $X=x$, respectively.
To apply the Gaussian maximum-entropy bound to the discrete counts,
we add independent uniform noise.
Let $\bm U$ be uniform on $[-1/2,1/2)^m$ and independent of $(\bm N,X,G)$.
Since $\Cov(\bm U)=\Id_m/12$, the covariance
$\bm\Sigma_g:=\Cov(\bm N+\bm U\mid G=g)$ satisfies
$\bm\Sigma_g\succeq\Id_m/12\succ\zero$.
Dithering and the Gaussian maximum-entropy bound give
\begin{equation}
 H(\bm N\mid G=g)
 \cmark{a}h(\bm N+\bm U\mid G=g)
 \lmark{b}\tfrac12\log_2\!\bigl((2\pi e)^m\det\bm\Sigma_g\bigr),
 \label{eq:dither-conditional-bound}
\end{equation}
where (a) is the conditional vector form of Massey's
identity~\cite[Sec.~II, Eq.~(6)]{Massey1988} proved in
Appendix~\proofref{app:dither-proof}{dither}, and (b) follows
from the Gaussian maximum-entropy
bound~\cite[Thm.~8.6.5]{CoverThomas2006}.

The law of total covariance and the independence of $\bm U$ give
\begin{equation}
 \bm\Sigma_g
 =\underbrace{
   \mathbb E_{X\mid g}
   \left[\Cov(\bm N\mid X,G=g)\right]}
   _{\bm A_g\ }
 +\underbrace{
   \Cov_{X\mid g}
   \left(\mathbb E_{\bm N\mid X,g}[\bm N]\right)}
   _{\bm B_g\ }
 +\tfrac1{12}\Id_m.
 \label{eq:dither-covariance-proof}
\end{equation}
For fixed $G=g$, $\bm A_g$ averages the channel noise covariance
over $X$ and $\bm B_g$ is the covariance of the conditional mean.
We first bound the eigenvalues of $\bm A_g$ by its trace. Using
$N_y=\sum_{t=1}^n\mathds{1}\{\widetilde Y_t=y\}$, we obtain
\[
 \begin{aligned}
 \tr\bm A_g
 &\cmark{a}
 \mathbb E_{X\mid g}\left[
 \sum_{y=1}^m\operatorname{Var}(N_y\mid X,G=g)
 \right]\cmark{b}
 \mathbb E_{X\mid g}\left[
 \sum_{y=1}^m\sum_{t=1}^n
 \operatorname{Var}(\mathds{1}\{\widetilde Y_t=y\}\mid X,G=g)
 \right]\\
 &\lmark{c}
 \mathbb E_{X\mid g}\left[
 \sum_{y=1}^m\sum_{t=1}^n
 \mathbb E_{\widetilde Y_t\mid X,g}[\mathds{1}\{\widetilde Y_t=y\}]
 \right]\cmark{d}
 \mathbb E_{X\mid g}\left[
 \sum_{y=1}^m\mathbb E_{N_y\mid X,g}[N_y]
 \right]\\
 &\cmark{e}
 \mathbb E_{\bm N\mid g}\left[\sum_{y=1}^m N_y\right]
 \lmark{f}n,
 \end{aligned}
\]
where (a) follows from the definition of $\bm A_g$
in~\eqref{eq:dither-covariance-proof} and the linearity of the trace,
(b) uses the conditional independence of the indicators across
$t$ for each fixed $y$ by~\eqref{eq:dmc-product},
(c) applies the Bernoulli variance bound $p(1-p)\le p$
to each indicator,
(d) uses the linearity of conditional expectation and
the definition of $N_y$,
(e) follows from the law of iterated expectation,
and (f) uses $\sum_{y=1}^m N_y\le n$.
Since $\bm A_g\succeq\zero$, each eigenvalue of $\bm A_g$
is at most $\tr\bm A_g$, which gives
$\bm A_g\preceq(\tr\bm A_g)\Id_m\preceq n\Id_m$.

\hypertarget{proof.meancolumns}{}%
To show that $\rank\bm B_g\le d_{\mathcal S}$, we identify the
subspace in which the conditional mean can vary as $X$ changes.
Let $x$ range over the conditional support of $X$ given $G=g$.
Define the centered conditional mean $\bm v_g(x)\in\R^m$ by
\begin{equation}
 \bm v_g(x)
 :=\mathbb E_{\bm N\mid x,g}[\bm N]
   -\mathbb E_{\bm N\mid g}[\bm N].
 \label{eq:bg-centered-mean}
\end{equation}
By the definition of $\bm B_g$ in~\eqref{eq:dither-covariance-proof},
\begin{equation}
 \bm B_g
 =\mathbb E_{X\mid g}\bigl[\bm v_g(X)\bm v_g(X)^\top\bigr]
 =\sum_x P_{X\mid G}(x\mid g)\bm v_g(x)\bm v_g(x)^\top.
 \label{eq:bg-decomposition}
\end{equation}

Let $\bP'\in\R^{m\times\NX}$ consist of the first $m$ rows of $\bP$.
Let $\bm\rho(x,g)$ denote the joint input type of the two words
specified by $(x,g)$ in~\eqref{eq:converse-side-information}.
We index the type by the input words since the encoders may be randomized.
The two means in~\eqref{eq:bg-centered-mean} satisfy
\begin{subequations}
\begin{align}
 \mathbb E_{\bm N\mid x,g}[\bm N]
 &\cmark{a}n\bP'\bm\rho(x,g),
 \label{eq:bg-mean-input}\\
 \mathbb E_{\bm N\mid g}[\bm N]
 &\cmark{b}\mathbb E_{X\mid g}\!
   \left[\mathbb E_{\bm N\mid X,g}[\bm N]\right]
 \cmark{c}n\bP'\mathbb E_{X\mid g}[\bm\rho(X,g)],
 \label{eq:bg-mean-g}
\end{align}
\end{subequations}
where (a) multiplies the first $m$ entries of the mean output type
in~\eqref{eq:actual-mean} by $n$, (b) averages over $X$ given $G=g$,
and (c) substitutes~\eqref{eq:bg-mean-input} and uses linearity.

For $\mathcal S=\{i\}$, let $(x_{1,t},x_{2,t})$ be the input
pair at position $t$. Given $G=g=\bm x_{\bar i}^n$,
\[
\begin{aligned}
\bm S_i\bm\rho(x,g)
&\cmark{a}\frac1n\sum_{t=1}^n
\bm S_i\bm e_{x_{1,t},x_{2,t}}\cmark{b}\frac1n\sum_{t=1}^n
\bm e_{x_{\bar i,t}}\cmark{c}\bm P_{\bm x_{\bar i}^n},
\end{aligned}
\]
where (a) expands the joint input type in the standard basis,
(b) applies the marginal map $\bm S_i$, and (c) uses the empirical
PMF of sender~$\bar i$.
For $\mathcal S=\{1,2\}$, every joint input type has unit mass.
Let $\bm F:=\bm S_i$ for $\mathcal S=\{i\}$ and
$\bm F:=\one_{\NX}^\top$ for $\mathcal S=\{1,2\}$. Thus
\begin{equation}
 \bm F\bm\rho(x,g)=
 \begin{cases}
  \bm P_{\bm x_{\bar i}^n},
    & \mathcal S=\{i\},\quad g=\bm x_{\bar i}^n,\\
  1, & \mathcal S=\{1,2\}.
 \end{cases}
 \label{eq:sender1-marginal-invariance}
\end{equation}
Since $\bm F\bm\rho(x,g)$ is constant in $x$ for fixed $g$,
\[
 \bm F\bigl(\bm\rho(x,g)-\mathbb E_{X\mid g}[\bm\rho(X,g)]\bigr)
 =\bm F\bm\rho(x,g)-\mathbb E_{X\mid g}[\bm F\bm\rho(X,g)]
 =\zero.
\]
Consequently,
\begin{equation}
 \bm v_g(x)
 \cmark{a}n\bP'\bigl(\bm\rho(x,g)
   -\mathbb E_{X\mid g}[\bm\rho(X,g)]\bigr)
 \overset{\mathrm{(b)}}{\in}\bP'\ker\bm F,
 \label{eq:bg-centered-mean-subspace}
\end{equation}
where (a) substitutes~\eqref{eq:bg-mean-input} and~\eqref{eq:bg-mean-g}
into~\eqref{eq:bg-centered-mean}, and (b) follows because the centered
input type belongs to $\ker\bm F$.

For $j\in[1:m]$, let $v_{g,j}(x)$ be the $j$-th entry of $\bm v_g(x)$.
By~\eqref{eq:bg-decomposition} and~\eqref{eq:bg-centered-mean-subspace},
the $j$-th column of $\bm B_g$ satisfies
\begin{equation}
 \bm B_g\bm e_j
 =\sum_x P_{X\mid G}(x\mid g)v_{g,j}(x)\bm v_g(x)
 \in\bP'\ker \bm F.
 \label{eq:bg-rank-bound}
\end{equation}
Each column is a linear combination of the vectors $\bm v_g(x)$,
so $\col(\bm B_g)\subseteq\bP'\ker \bm F$.
Since deleting the last coordinate cannot increase dimension, we obtain
\begin{subequations}
\begin{equation}
 \rank\bm B_g\le\dim(\bP'\ker \bm F)\le\dim(\bP\ker \bm F).
 \label{EQ_Bg_ineq}
\end{equation}
For $\mathcal S=\{i\}$, the last dimension equals $d_i$
by~\eqref{eq:channel-dimensions}.
For $\mathcal S=\{1,2\}$, each column of $\bP$ sums to one, so
$\bm F=\one_{\NX}^\top=\one_{\NY}^\top\bP$. Thus
$\bP\bm z=\zero$ implies $\bm F\bm z=0$, which proves
\begin{equation}
 \ker\bP\subseteq\ker\bm F.
 \label{eq:bg-kernel-inclusion}
\end{equation}
\end{subequations}
For this sum-rate case, rank--nullity applied to the restriction
of $\bP$ to $\ker\bm F$ gives
\begin{equation}
 \begin{aligned}
 \dim(\bP\ker\bm F)
 &=\dim\ker\bm F-\dim(\ker\bm F\cap\ker\bP)
 \cmark{a}\dim\ker\bm F-\dim\ker\bP\\
 &\cmark{b}(\NX-1)-(\NX-\rank\bP)
 \cmark{c}d,
 \end{aligned}
\end{equation}
where (a) uses~\eqref{eq:bg-kernel-inclusion}, (b) applies
rank--nullity to $\bm F$ and $\bP$ with $\rank\bm F=1$, and
(c) uses~\eqref{eq:channel-dimensions}. Hence~\eqref{EQ_Bg_ineq}
gives $\rank\bm B_g\le d_{\mathcal S}$ in both cases.

It remains to bound the determinant. At most $d_{\mathcal S}$
eigenvalues of $\bm\Sigma_g$ can grow faster than linearly in $n$.
Let $\lambda_j(\cdot)$ denote the $j$th largest eigenvalue and set
$c:=n+1/12$.
By~\eqref{eq:dither-covariance-proof} and $\bm A_g\preceq n\Id_m$,
we have $\bm\Sigma_g\preceq c\Id_m+\bm B_g$.
Weyl's monotonicity principle~\cite[Cor.~9.9]{Tropp2022} then gives
\begin{equation}
 \lambda_j(\bm\Sigma_g)\le c+\lambda_j(\bm B_g),
 \qquad 1\le j\le m.
 \label{eq:count-eigenvalue-bound}
\end{equation}
Since $\rank\bm B_g\le d_{\mathcal S}$, we have
$\lambda_j(\bm B_g)=0$ for $j>d_{\mathcal S}$.
Since $\Cov(\bm N\mid G=g)=\bm A_g+\bm B_g$ and
$\bm A_g\succeq\zero$, each eigenvalue of $\bm B_g$ satisfies
\[
 \lambda_j(\bm B_g)
 \lmark{a}\tr\bm B_g
 \lmark{b}\tr\Cov(\bm N\mid G=g)
 \lmark{c}\mathbb E_{\bm N\mid g}[\|\bm N\|_2^2]
 \lmark{d}n^2,
\]
where (a) uses $\bm B_g\succeq\zero$, (b) uses $\tr\bm A_g\ge0$,
(c) drops the squared norm of the mean, and (d) uses
$\|\bm N\|_2\le\|\bm N\|_1\le n$.
Substituting the eigenvalue bounds into~\eqref{eq:dither-conditional-bound} gives
\begin{equation}
 \begin{aligned}
 \tfrac12\log_2\!\bigl((2\pi e)^m\det\bm\Sigma_g\bigr)
 &\lmark{a}
 \tfrac12\sum_{j=1}^m
 \log_2\!\bigl(2\pi e(c+\lambda_j(\bm B_g))\bigr)\\
 &\cmark{b}
 \tfrac m2\log_2(2\pi e c)
 +\tfrac12\sum_{j=1}^{d_{\mathcal S}}
 \log_2\!\left(1+\frac{\lambda_j(\bm B_g)}{c}\right)\\
 &\lmark{c}
 \tfrac m2\log_2(3\pi e n)
 +\tfrac{d_{\mathcal S}}2\log_2(2n),
 \end{aligned}
 \label{eq:directional-variances}
\end{equation}
where (a) writes the determinant as the product of the eigenvalues
and uses~\eqref{eq:count-eigenvalue-bound}, (b) factors out $c$
and uses $\lambda_j(\bm B_g)=0$ for $j>d_{\mathcal S}$, and
(c) uses $c\le3n/2$ and $1+n^2/c\le1+n\le2n$ for $n\ge1$.
Substituting~\eqref{eq:directional-variances}
into~\eqref{eq:dither-conditional-bound} and averaging over $G$ gives
\begin{equation}
 H(\bm N\mid G)
 \le\tfrac{m+d_{\mathcal S}}2\log_2 n
 +\tfrac m2\log_2(3\pi e)+\tfrac{d_{\mathcal S}}2
 \le\tfrac{m+d_{\mathcal S}}2\log_2 n+\textsf{C}_m,
 \label{eq:covrank-average}
\end{equation}
where the last inequality uses $d_{\mathcal S}\le m$ and
$\textsf{C}_m=\tfrac m2\log_2(6\pi e)$.
\end{proof}

\begin{proof}[Proof of Lemma~\ref{lem:count-entropy-lower}]
\leavevmode\hypertarget{proof.count-entropy-lower}{}%
Recall from~\eqref{eq:converse-side-information} that
$V=(\bm X_1^n,\bm X_2^n)$ denotes the pair of input words.
Fix $v=(\bm x_1^n,\bm x_2^n)\in\supp V$ and condition on $V=v$.

Since entropy is at least min-entropy,
\begin{equation}
 H(\bm N\mid V=v)
 \ge-\log_2\max_{\bm a}
 \Pr\{\bm N=\bm a\mid V=v\},
 \label{eq:count-min-entropy}
\end{equation}
where $\bm a\in\Z_{\ge0}^m$ denotes a realization of $\bm N$,
with $m=\NY-1$.
Thus, it suffices to show that
\begin{equation}
 \max_{\bm a}\Pr\{\bm N=\bm a\mid V=v\}
 \le\textsf{C}_W n^{-m/2}.
 \label{eq:count-peak-target}
\end{equation}

The output PMF can vary across positions because the input
symbol pair can vary.
To apply the method of types, we first identify a sufficiently
large set of positions with a common output PMF.

Choose a most frequent input symbol pair
$(x_1^\star,x_2^\star)$ in $v$ and define
$
 \mathcal I:=
 \{j\in\{1,\ldots,n\}:
 (x_{1,j},x_{2,j})=(x_1^\star,x_2^\star)\}.
$
Since there are $\NX$ possible input symbol pairs,
$t:=|\mathcal I|\ge n/\NX$.
Let $\bm\omega=(\omega_y)_{y\in\calY}$ denote the common
output PMF on $\mathcal I$, where, by~\eqref{eq:positive},
$
 \omega_y:=W(y\mid x_1^\star,x_2^\star)
 \ge\nu,\qquad y\in\calY.
$

Before permutation, let $\bm K,\bm D\in\Z_{\ge0}^{\NY}$
denote the output count vectors on $\mathcal I$ and
$\mathcal I^c:=[1:n]\setminus\mathcal I$,
respectively.
By~\eqref{eq:dmc-product},
\begin{subequations}
\begin{equation}
 \begin{aligned}
 P_{\widetilde{\bm Y}^n\mid V}
   (\widetilde{\bm y}^n\mid v)=\prod_{j=1}^n
   W(\widetilde y_j\mid x_{1,j},x_{2,j})=\underbrace{\prod_{j\in\mathcal I}
   W(\widetilde y_j\mid x_{1,j},x_{2,j})}
   _{\text{Outputs determining }\bm K}
   \underbrace{\prod_{j\in\mathcal I^c}
   W(\widetilde y_j\mid x_{1,j},x_{2,j})}
   _{\text{Outputs determining }\bm D}.
 \end{aligned}
 \label{eq:count-factorization}
\end{equation}
By~\eqref{eq:count-factorization}, the two groups of outputs
are conditionally independent given $V=v$, and so are their
count vectors $\bm K$ and $\bm D$.
The $t$ outputs on $\mathcal I$ are independent with common PMF
$\bm\omega$, so $\bm K$ has a multinomial distribution with
parameters $(t,\bm\omega)$.

For $\bm k\in\Z^{\NY}$, define
$
 f(\bm k):=\Pr\{\bm K=\bm k\mid V=v\},
$
with $f(\bm k)=0$ for infeasible count vectors.
Let $\bm u$ and $\bm d$ denote realizations of
$\bm K+\bm D$ and $\bm D$, respectively.
Then
\begin{equation}
 \begin{aligned}
 \max_{\bm a}\Pr\{\bm N=\bm a\mid V=v\}
 &\cmark{a}\max_{\bm u}
   \Pr\{\bm K+\bm D=\bm u\mid V=v\}\\
 &\cmark{b}\max_{\bm u}
   \sum_{\bm d}
   \Pr\{\bm D=\bm d\mid V=v\}
   f(\bm u-\bm d)\\
 &\lmark{c}\max_{\bm k}f(\bm k),
 \end{aligned}
 \label{eq:count-peak-reduction}
\end{equation}
\end{subequations}
where (a) holds because permutation preserves counts and
$
{
\boldsymbol K+\boldsymbol D
=
\begin{bmatrix}
\boldsymbol N\\[2pt]
n-\boldsymbol 1_m^\top\boldsymbol N
\end{bmatrix},
}
$
(b) conditions on $\bm D$ and uses the conditional
independence in~\eqref{eq:count-factorization},
and (c) bounds a weighted average by its largest term.

For each $\bm k\in\Z_{\ge0}^{\NY}$ satisfying
$\sum_y k_y=t$, let $\bm p:=\bm k/t$ denote the corresponding
output type and $\mathcal T^t(\bm p)$ its type class.
By the method of types, we obtain
\begin{equation}
 \begin{aligned}
 f(\bm k)
 &\cmark{a}|\mathcal T^t(\bm p)|
   2^{-t[H(\bm p)+D(\bm p\Vert\bm\omega)]}\lmark{b}
   \frac{\sqrt t}
   {\prod_{y\in\calY}\sqrt{\max\{1,k_y\}}}
   2^{-tD(\bm p\Vert\bm\omega)},
 \end{aligned}
 \label{eq:refined-type-probability}
\end{equation}
where (a) follows from
\cite[Lemma~2.6, Eq.~(2.5)]{CsiszarKorner2011},
and (b) applies the refined type-class cardinality bound
in~\cite[Problem~2.2, p.~26]{CsiszarKorner2011}.
Specifically, letting
$s(\bm p):=|\{y\in\calY:p_y>0\}|$, we have
\[
 \begin{aligned}
 |\mathcal T^t(\bm p)|
 &\le
 \frac{2^{tH(\bm p)}}
 {(2\pi t)^{(s(\bm p)-1)/2}}
 \prod_{y:p_y>0}\frac1{\sqrt{p_y}}\le
 \frac{\sqrt t\,2^{tH(\bm p)}}
 {\prod_{y\in\calY}\sqrt{\max\{1,k_y\}}},
 \end{aligned}
\]
where the last inequality uses $p_y=k_y/t$
and $s(\bm p)\ge1$.
Substituting this bound into (a) and canceling
$2^{tH(\bm p)}$ with $2^{-tH(\bm p)}$ gives (b).

To obtain the desired factor $t^{-m/2}$
in~\eqref{eq:refined-type-probability}, we seek a strictly
positive PMF $\bm r=(r_y)_{y\in\calY}$ such that
\begin{align}
    2^{-tD(\bm p\Vert\bm\omega)}
 \le\prod_{y\in\calY}\sqrt{\frac{r_y}{\omega_y}}\label{EQ_2_to_div}   
\end{align}
and $tr_y/\max\{1,k_y\}$ is uniformly bounded.

Inequality~\eqref{EQ_2_to_div} holds if the logarithm of the
right-hand side divided by the left-hand side is nonnegative.
Using $tp_y=k_y$, we can write this logarithm as
\begin{equation}
 tD(\bm p\Vert\bm\omega)-\frac12\sum_y\log_2\frac{\omega_y}{r_y}
 =tD(\bm p\Vert\bm r)+\sum_y\left(k_y+\frac12\right)
 \log_2\frac{r_y}{\omega_y}.
 \label{EQ_tD}
\end{equation}
The first term on the right is nonnegative. To make the second
a positive multiple of $D(\bm r\Vert\bm\omega)$, choose $r_y$
proportional to $k_y+1/2$. Since $\sum_y k_y=t$, this gives
\[
 r_y:=\frac{k_y+1/2}
 {\sum_{y'\in\calY}(k_{y'}+1/2)}
 =\frac{k_y+1/2}{t+\NY/2},
 \qquad y\in\calY.
\]
Substituting this PMF into~\eqref{EQ_tD} gives
\begin{equation}
 \begin{aligned}
 tD(\bm p\Vert\bm\omega)-\frac12\sum_y\log_2\frac{\omega_y}{r_y}
 &\cmark{a}tD(\bm p\Vert\bm r)
 +\left(t+\frac{\NY}{2}\right)D(\bm r\Vert\bm\omega)
 \overset{\mathrm{(b)}}{\ge}0,
 \end{aligned}
 \label{eq:count-divergence}
\end{equation}
where (a) uses $k_y+1/2=(t+\NY/2)r_y$, and (b) uses
nonnegativity of relative entropy. This proves~\eqref{EQ_2_to_div}.
Moreover, $k_y+1/2\le(3/2)\max\{1,k_y\}$ even when $k_y=0$, so
\begin{equation}
 \frac{r_y}{\max\{1,k_y\}}
 =\frac{k_y+1/2}{(t+\NY/2)\max\{1,k_y\}}
 \le\frac{3}{2t}.
 \label{EQ_r_over_max}
\end{equation}
Combining these estimates yields
\begin{equation}
 \begin{aligned}
 f(\bm k)
 &\lmark{a}
 \sqrt t\prod_y
 \sqrt{\frac{r_y}{\omega_y\max\{1,k_y\}}}\lmark{b}
 \sqrt t\left(\frac{3}{2t\nu}\right)^{\NY/2}\cmark{c}
 \left(\frac{3}{2\nu}\right)^{\NY/2}t^{-m/2}\lmark{d}\textsf{C}_W n^{-m/2},
 \end{aligned}
 \label{eq:multinomial-peak}
\end{equation}
where (a) substitutes~\eqref{EQ_2_to_div} into~\eqref{eq:refined-type-probability},
(b) uses~\eqref{EQ_r_over_max} and $\omega_y\ge\nu$,
(c) uses $m=\NY-1$, and (d) uses $t\ge n/\NX$ and
the definition of $\textsf{C}_W$ in~\eqref{eq:multinomial-constant}.

Since~\eqref{eq:multinomial-peak} holds for every $\bm k$,
combining~\eqref{eq:count-peak-reduction}
and~\eqref{eq:multinomial-peak}
establishes~\eqref{eq:count-peak-target}.
Finally, substituting~\eqref{eq:count-peak-target}
into~\eqref{eq:count-min-entropy} yields
\begin{equation}
 \begin{aligned}
 H(\bm N\mid V=v)
 &\ge-\log_2\left(\textsf{C}_W n^{-m/2}\right)=\frac m2\log_2 n-\textsf{c}_W.
 \end{aligned}
 \label{eq:multinomial-entropy}
\end{equation}
The bound holds for every $v\in\supp V$ and every $n\ge1$.
\end{proof}

\subsection{Conditional entropy under uniform dithering}
\label{app:dither-proof}
\begin{proof}[Proof of~\eqref{eq:dither-conditional-bound}(a)]
\leavevmode\hypertarget{proof.dither}{}%
Fix $g\in\supp G$ as in Lemma~\ref{lem:covrank}, and consider the
$m=\NY-1$ retained counts $\bm N\in\Z_{\ge0}^m$, with
$N_{\NY}=n-\sum_{y=1}^m N_y$. Following the unit-cube construction
in~\cite[Sec.~7.3.1, p.~180]{WainwrightJordan2008}, let $\bm U$ be
uniform on $\mathcal U:=[-1/2,1/2)^m$ and independent of $(\bm N,G)$,
and let $\bm Z:=\bm N+\bm U$. Then
\begin{align}
 H(\bm N\mid G=g)
 &\overset{\mathrm{(a)}}{=} H(\bm N\mid G=g)-H(\bm N\mid\bm Z,G=g)
 \overset{\mathrm{(b)}}{=} I(\bm N;\bm Z\mid G=g) \notag\\
 &\overset{\mathrm{(c)}}{=} h(\bm Z\mid G=g)-h(\bm Z\mid\bm N,G=g)
 \overset{\mathrm{(d)}}{=} h(\bm Z\mid G=g),
 \label{eq:dither-chain}
\end{align}
where (a) uses $N_y=\lfloor Z_y+\tfrac12\rfloor$ for $y\in[1:m]$,
(b) expresses mutual information using discrete entropies,
(c) expresses it using differential entropies, and
(d) uses $h(\bm Z\mid\bm N=\bm k,G=g)=h(\bm U)=0$ because the
conditional distribution is uniform on the translated unit cube
$\bm k+\mathcal U$.
\end{proof}

\begingroup
\def\BIBdecl{\linespread{1.28}\selectfont\setlength{\itemsep}{0pt}\setlength{\parsep}{0pt}}
\PMACbib
\bibliography{PMAC_coding_refs_r36_isit}
\endgroup
\end{document}